\documentclass[%
 reprint,
 superscriptaddress,
 amsmath,amssymb,
 aps,
prl,
]{revtex4-2}

\usepackage{color}
\usepackage{xcolor}
\usepackage{graphicx}
\usepackage{dcolumn}
\usepackage{bm}
\usepackage{subfigure}
\usepackage[squaren]{SIunits}

\begin{document}

\preprint{APS/123-QED}

\title{Plasma wakefield acceleration driven by harmonically prebunched high-energy proton beams}

\author{Zhiyan Yang}
\author{Yuekai Chen}
\author{Qianyi Ma}
\author{Letian Liu}
\author{Zewei Xu}
\author{Kejin Han}
\affiliation{State Key Laboratory of Nuclear Physics and Technology, and Key Laboratory of HEDP of the Ministry of Education, CAPT, School of Physics, Peking University, Beijing 100871, China}
\author{Jie Liu}
\author{Jiancheng Yang}
\affiliation{Institute of Modern Physics, Chinese Academy of Sciences, Lanzhou, 730000, China}
\affiliation{University of Chinese Academy of Sciences, Beijing, 100049, China}
\author{Guoxing Xia}
\affiliation{University of Manchester, Manchester M13 9PL, United Kingdom}
\affiliation{Cockcroft Institute, Warrington WA4 4AD, United Kingdom}
\author{Kedong Wang}
\author{Xinlu Xu}
\email[]{xuxinlu@pku.edu.cn}
\affiliation{State Key Laboratory of Nuclear Physics and Technology, and Key Laboratory of HEDP of the Ministry of Education, CAPT, School of Physics, Peking University, Beijing 100871, China}
\affiliation{Beijing Laser Acceleration Innovation Center, Huairou, Beijing, 101400, China}
\author{Xueqing Yan}
\email[]{x.yan@pku.edu.cn}
\affiliation{State Key Laboratory of Nuclear Physics and Technology, and Key Laboratory of HEDP of the Ministry of Education, CAPT, School of Physics, Peking University, Beijing 100871, China}
\affiliation{Beijing Laser Acceleration Innovation Center, Huairou, Beijing, 101400, China}
\affiliation{Institute of Guangdong Laser Plasma Technology, Baiyun, Guangzhou, 510540, China}
\author{Warren B. Mori}
\affiliation{Department of Physics and Astronomy, University of California Los Angeles, Los Angeles, California 90095, USA}
\affiliation{Department of Electrical Engineering, University of California Los Angeles, Los Angeles, California 90095, USA}

\date{December 1, 2026}


\begin{abstract}
Self-modulated plasma wakefield acceleration driven by long proton beams offers a path to single-stage TeV-class energy gains for future compact lepton colliders. However, even with seeding, self-modulation causes severe proton loss and reduces the wake phase velocity during growth, while competing with the hosing instability. Here, we propose prebunching the entire proton beam at multiples of the plasma wavelength using an RF cavity followed by a magnetic chicane. For AWAKE parameters, this approach achieves nearly 100\% current modulation within a $\sim100$ m chicane. Theory and particle-in-cell simulations indicate that the resulting pulse train induces a strong initial wakefield that significantly increases the retention of effective drive protons as the beam evolves self-consistently. Consequently, the saturated accelerating field is doubled compared to seeding methods. Furthermore, the proposed scheme mitigates phase slippage by bypassing the instability stage. Three-dimensional simulations confirm drastically enhanced tolerance to initial hosing seeds.
\end{abstract}

\maketitle


Plasma-based acceleration (PBA) can sustain acceleration gradients orders of magnitude higher than conventional accelerators \cite{PhysRevLett.43.267, chen1985acceleration}, offering a viable path toward miniaturizing next-generation high-energy colliders \cite{adli2013beamdrivenplasmawakefieldlinear, caldwell2025protondrivenplasmawakefieldacceleration}. The primary drivers of PBA are ultrashort laser pulses and electron beams. However, limited by the stored energy of the drivers, the energy gain achieved in these PBAs is typically around $10\text{ GeV}$ \cite{blumenfeld2007energy, litos2014high, aniculaesei2024acceleration, PhysRevLett.133.255001}, far below collider demands. Utilizing high-energy proton beams can boost the single-stage energy gain to the TeV regime. Proton-driven wakefield acceleration has been successfully demonstrated in the Advanced Wakefield (AWAKE) experiment at CERN using $400\text{-GeV}$ protons \cite{adli2018acceleration}. 

Since available high-energy proton bunches ($\sim 10\text{ cm}$) are much longer than the plasma wavelength ($\sim 1\text{ mm}$), they must rely on the self-modulation instability (SMI) to form microbunch trains to resonantly drive plasma wakes---a scheme known as self-modulated plasma wakefield acceleration (SM-PWFA) \cite{PhysRevLett.104.255003, Lotov2011PoP, Calwell2011PoP, PhysRevLett.107.145002, PhysRevLett.107.145003, Vieira2012PoP, Fang2014, PhysRevLett.122.054801, PhysRevLett.122.054802}. To ensure reproducible wake excitation for accelerator applications, relativistic ionization front (RIF) seeding \cite{Lotov2013PRAB, Schroeder2013PoP, Siemon2013PoP, PhysRevLett.126.164802} and electron-beam seeding \cite{Muggli_2020, verra2021seeding, PhysRevLett.129.024802} have been developed. Although GeV-scale electron acceleration has been demonstrated \cite{adli2018acceleration}, SM-PWFA still suffers from the loss of more than half of the drive protons due to defocusing wakefields, a reduced wake phase velocity during SMI growth \cite{PhysRevLett.107.145002, PhysRevLett.107.145003}, and destructive coupling to the hosing instability (HI) over long acceleration distances \cite{PhysRevE.86.026402, PhysRevLett.132.075001}.

In this Letter, we introduce a new operating regime for proton-driven PBA, enabled by modulating the beam current profile with a radio-frequency (RF) cavity and a magnetic chicane. A large imposed energy modulation produces an effective pulse train with pronounced current peaks after a technically feasible chicane, featuring a strong spectral component at the plasma frequency, itself a high harmonic of the RF frequency. This pulse train initially excites intense plasma wakefields, which subsequently drive self-modulation and wakefield growth, as demonstrated by particle-in-cell (PIC) simulations. The resulting saturated acceleration gradient is twice that of seeded SM-PWFA, owing to the retention of a much larger fraction of drive protons for wake excitation. Furthermore, the backward phase shift of the wakefield is significantly reduced by bypassing the instability stage, allowing direct on-axis injection of the witness beam. Moreover, in PIC simulations, the proposed scheme exhibits substantially enhanced tolerance to initial hosing seeds that may arise from proton beam imperfections. This more controllable proton-driven PBA scheme may pave the way for compact TeV-class lepton colliders.

\begin{figure}[!htbp]
\includegraphics[width=\linewidth]{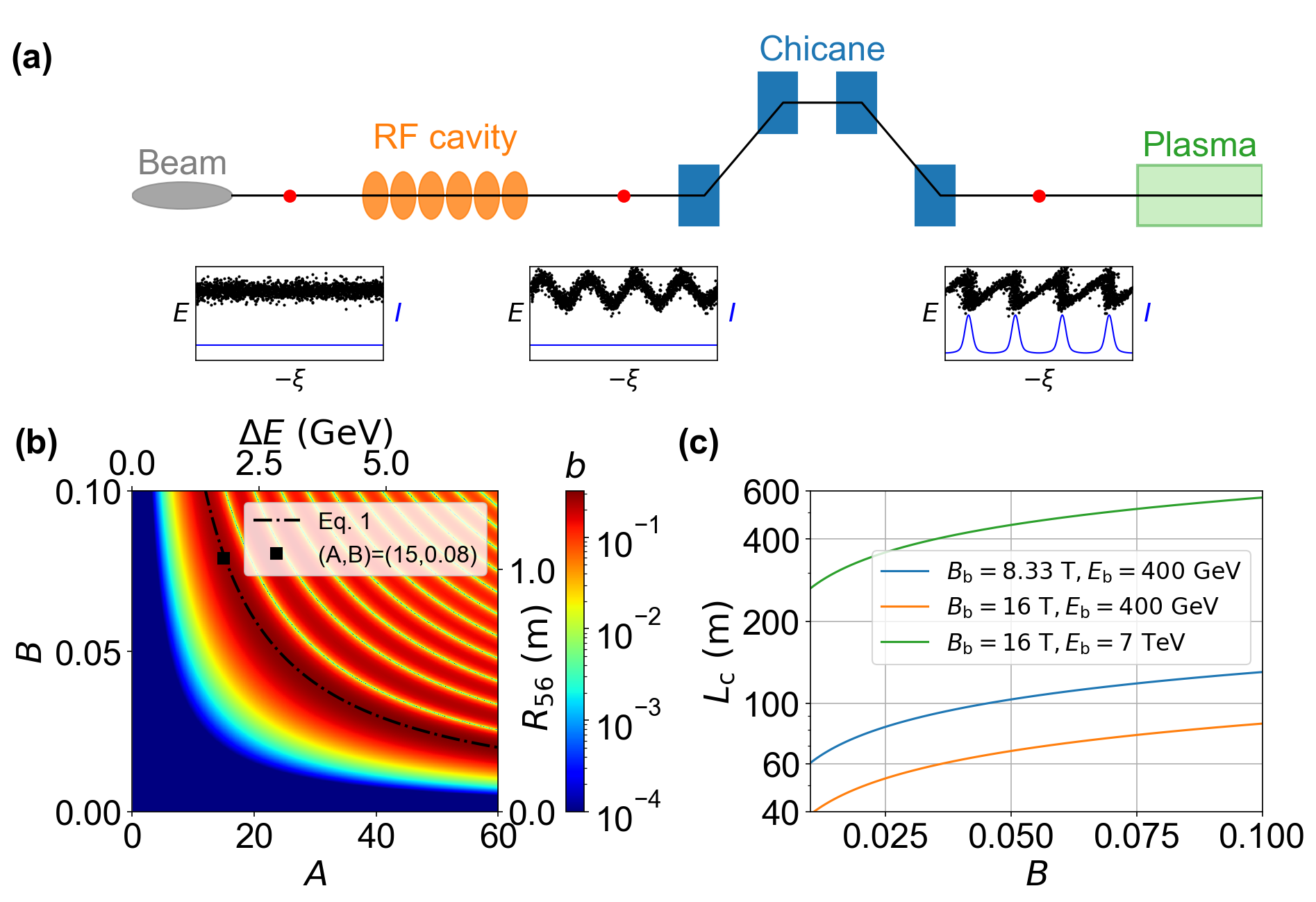}
\caption{\label{fig:1} (a) Schematic of bunched-proton-driven PBA: an energy modulation is imprinted on the beam by an RF cavity and converted into a density modulation after a chicane, yielding a significant spectral component at the plasma frequency. The three insets show the beam longitudinal phase space (black dots) and corresponding current profile (blue curve) at different longitudinal positions (indicated by red dots). (b) Bunching factor $b$ as a function of $A$ and $B$. (c) Chicane length $L_\mathrm{c}$ as a function of $B$ for $\sigma_\mathrm{E}/E_\mathrm{b}=0.03\%$.}
\end{figure}

The proposed bunched-proton-driven PBA scheme is illustrated in Fig.~\ref{fig:1}(a). We consider a charged-particle beam with an initial energy distribution $f_0(p) = \frac{N_0}{\sqrt{2\pi}}\exp\left(-\frac{p^2}{2}\right)$, where $N_0$ is the total particle number, $p=(E-E_\mathrm{b})/\sigma_\mathrm{E}$ is the normalized energy deviation, and $E_\mathrm{b}$ and $\sigma_\mathrm{E}$ denote the mean beam energy and the rms energy spread, respectively. After passing through an RF cavity, the beam is imprinted with a sinusoidal energy modulation [middle inset of Fig.~\ref{fig:1}(a)], such that $p \rightarrow p - A\sin(k_\mathrm{RF}\xi)$, where $A=\Delta E/\sigma_\mathrm{E}$, $k_\mathrm{RF}$ is the RF wavenumber, and $\xi \equiv ct - z$ is the co-moving coordinate. A subsequent magnetic chicane introduces energy-dependent path lengths [right inset in Fig.~\ref{fig:1}(a)], i.e., $\xi \rightarrow \xi - R_{56}\frac{p\sigma_\mathrm{E}}{E_\mathrm{b}}$, where $R_{56}$ characterizes the chicane longitudinal dispersion. Consequently, the phase-space distribution after the RF cavity and the chicane becomes $f(\xi,p)=\frac{N_0}{\sqrt{2\pi}}\exp\{-\frac{1}{2}\left[p+A\sin(k_\mathrm{RF}\xi + Bp)\right]^2\}$, where $B=k_\mathrm{RF}R_{56}\frac{\sigma_\mathrm{E}}{E_\mathrm{b}}$ is a dimensionless quantity. When the beam portion with negative energy chirp within each RF period is rotated nearly vertical in longitudinal phase space, a train of sharp current spikes is formed, containing significant spectral components at high harmonics of the RF frequency $k_\mathrm{RF}$. This bunching mechanism is analogous to high-gain harmonic generation (HGHG) widely used in free-electron laser (FEL) facilities, where a laser pulse and a magnetic modulator are employed to imprint energy modulations at optical wavelengths \cite{yu1991generation, yu2000high, allaria2013two}.

The proton beam used in AWAKE has a mean energy of $E_\mathrm{b}=400\,\mathrm{GeV}$, a relative energy spread of $\sigma_\mathrm{E}/E_\mathrm{b}=0.03\%$, and a bunch population of $N_0=3\times10^{11}$ \cite{Muggli_2018_PPCF, PhysRevLett.129.024802}. Its rms bunch length and transverse size are $\sigma_z=7\,\mathrm{cm}$ and $\sigma_r=0.2\,\mathrm{mm}$, respectively, with a normalized emittance of $\epsilon_\mathrm{n}=2.85\,\mu\mathrm{m}$. We consider a background plasma density of $n_\mathrm{p}=1.14\times10^{14}\,\mathrm{cm^{-3}}$, corresponding to AWAKE operational parameters \cite{PhysRevLett.129.024802}. Because the unmodulated bunch length is much longer than the plasma wavelength ($k_\mathrm{p}\sigma_z=140$, where $k_\mathrm{p}=\omega_\mathrm{p}/c$ is the plasma wavenumber and $\omega_\mathrm{p}=\sqrt{n_\mathrm{p}e^2/\epsilon_0 m_e}$ is the plasma frequency), it only excites a negligible initial wakefield. In SM-PWFA, RIF \cite{Lotov2013PRAB, Schroeder2013PoP, Siemon2013PoP, PhysRevLett.126.164802} or e-beam seeding \cite{Muggli_2020, verra2021seeding, PhysRevLett.129.024802} is indispensable to initiate a sufficiently large seed wake for SMI growth.

We use the bunching factor of the proton beam at the plasma wavenumber as an indicator of the initial wakefield amplitude, $b \equiv \frac{1}{N_0}\lvert\int f(\xi,p)e^{ik_\mathrm{p}\xi}\mathrm{d}\xi\mathrm{d}p\rvert$. The RIF scheme provides $b_\mathrm{RIF}\approx 0.0057$. After harmonic bunching, $b$ at a given harmonic number $m$ can be analytically integrated as $b(m,A,B)=\lvert e^{-\frac{1}{2}(mB)^2}J_{m}(mAB) \rvert$, where $J_m$ is the $m^\mathrm{th}$-order Bessel function of the first kind \cite{yu1991generation, yu2000high}. When $A\gg1$, the maximum bunching factor occurs approximately where $J_m(mAB)$ is maximized. For $m>4$, $J_m$ reaches its maximum when its argument is equal to $m+0.81m^{\frac{1}{3}}$; thus, the optimal $B$ is
\begin{align}
    B\approx (1+0.81m^{-2/3})/A, \label{eq:optimzed_B}
\end{align}
which corresponds to $b\approx 0.67 m^{-1/3}$ when $mB\ll 1$ \cite{EEHG_PhysRevLett.102.074801}. Utilizing an X-band RF cavity with $f_\mathrm{RF}=12\,\mathrm{GHz}=\frac{1}{8}f_\mathrm{p}$, the dependence of $b$ on $A$ and $B$ is displayed in Fig.~\ref{fig:1}(b), showing good agreement with Eq.~\eqref{eq:optimzed_B}.

The maximum velocity spread among protons induced by the energy modulation is $\delta v\approx 2A\frac{\sigma_\mathrm{E}}{E_\mathrm{b}}\frac{c}{(E_\mathrm{b}/m_\mathrm{p}c^2)^2}$, where $m_\mathrm{p}$ is the proton rest mass. The resulting debunching of current spikes is negligible for $400\text{-GeV}$ protons when $A$ ranges from tens to $\sim 100$. For instance, even at $A=100$, the maximum longitudinal separation of protons after a $1\text{-km}$ propagation distance is merely $0.33\,\mathrm{mm}$ ($0.67 k_\mathrm{p}^{-1}$). Benefiting from this tolerance for large $A$, we can achieve a bunching factor scaling as $b\propto m^{-1/3}$, which decays slowly with the harmonic number. This slow decay provides the flexibility to operate in higher-density plasmas in future experiments. In contrast, FELs impose stringent energy spread constraints that typically limit $A$ to values on the order of unity, resulting in an exponential decay of $b$ with harmonic order $m$ \cite{yu1991generation, EEHG_PhysRevLett.102.074801}.

As indicated by the black square in Fig.~\ref{fig:1}(b), we choose $A=15$ and $B=0.08$ to achieve $b=0.26 \gg b_\mathrm{RIF}$. For the AWAKE beam, this corresponds to an energy modulation amplitude of $\Delta E=1.8\,\mathrm{GeV}$. Because state-of-the-art X-band accelerating cavities can operate at gradients of $\sim 100\,\mathrm{MV/m}$ \cite{RF_cavity_PhysRevAccelBeams.24.081002, XLS_design_d_auria_2021_6375645}, an $18\text{-m}$-long cavity is sufficient. For a standard four-dipole chicane with drift distance $\Delta L=L_\mathrm{b}$, the dispersion is $R_{56}\approx \frac{10}{3}\theta^2 L_\mathrm{b}$, with single-dipole bending angle $\theta \approx e c B_\mathrm{b} L_\mathrm{b}/E_\mathrm{b}$. Using LHC-type superconducting dipoles ($B_\mathrm{b}=8.33\,\mathrm{T}$) \cite{LHC_main_dipole}, achieving the required $R_{56}\approx 1\,\mathrm{m}$ demands $L_\mathrm{b}\approx 19.7\,\mathrm{m}$ ($\theta\approx 0.12\,\mathrm{rad}$), yielding a total chicane length of $L_\mathrm{c}\approx 118\,\mathrm{m}$.

Eq.~\eqref{eq:optimzed_B} implies that a larger energy modulation amplitude $A$ relaxes the requirement on $B$, thereby easing that on the chicane. For example, increasing $A$ from 15 to 60 reduces the optimal $B$ from 0.08 to 0.02, compressing the chicane length to $75\,\mathrm{m}$. Moreover, advancing high-field magnet technology ($\sim 16\,\mathrm{T}$) can further downsize the system \cite{IHEP_13T_magnet, Fermilab_15T_magnet, CERN_16T_magnet}. Figure~\ref{fig:1}(c) illustrates the chicane length $L_\mathrm{c}$ as a function of $B$ for $400\text{-GeV}$ protons, with $B_\mathrm{b}=8.33\,\mathrm{T}$ and $16\,\mathrm{T}$ depicted by the blue and orange curves, respectively. The required chicane length remains between tens of meters and $\sim 100\,\mathrm{m}$. Since $L_\mathrm{c}\propto E_\mathrm{b}^{2/3}$ at fixed $B$ and $\sigma_\mathrm{E}/E_\mathrm{b}$, a chicane of several hundred meters would suffice even for $7\text{-TeV}$ proton beams when using $16\text{-T}$ magnets (green curve). In addition, novel accelerating structures operating at higher RF frequencies can reduce the harmonic number for a target plasma density, further relaxing the chicane dispersion, such as the $26\text{-GHz}$ dielectric wakefield structures developed at the Argonne Wakefield Accelerator Facility \cite{jing2022continuous}.

\begin{figure}[!htbp]
\includegraphics[width=1.0\linewidth]{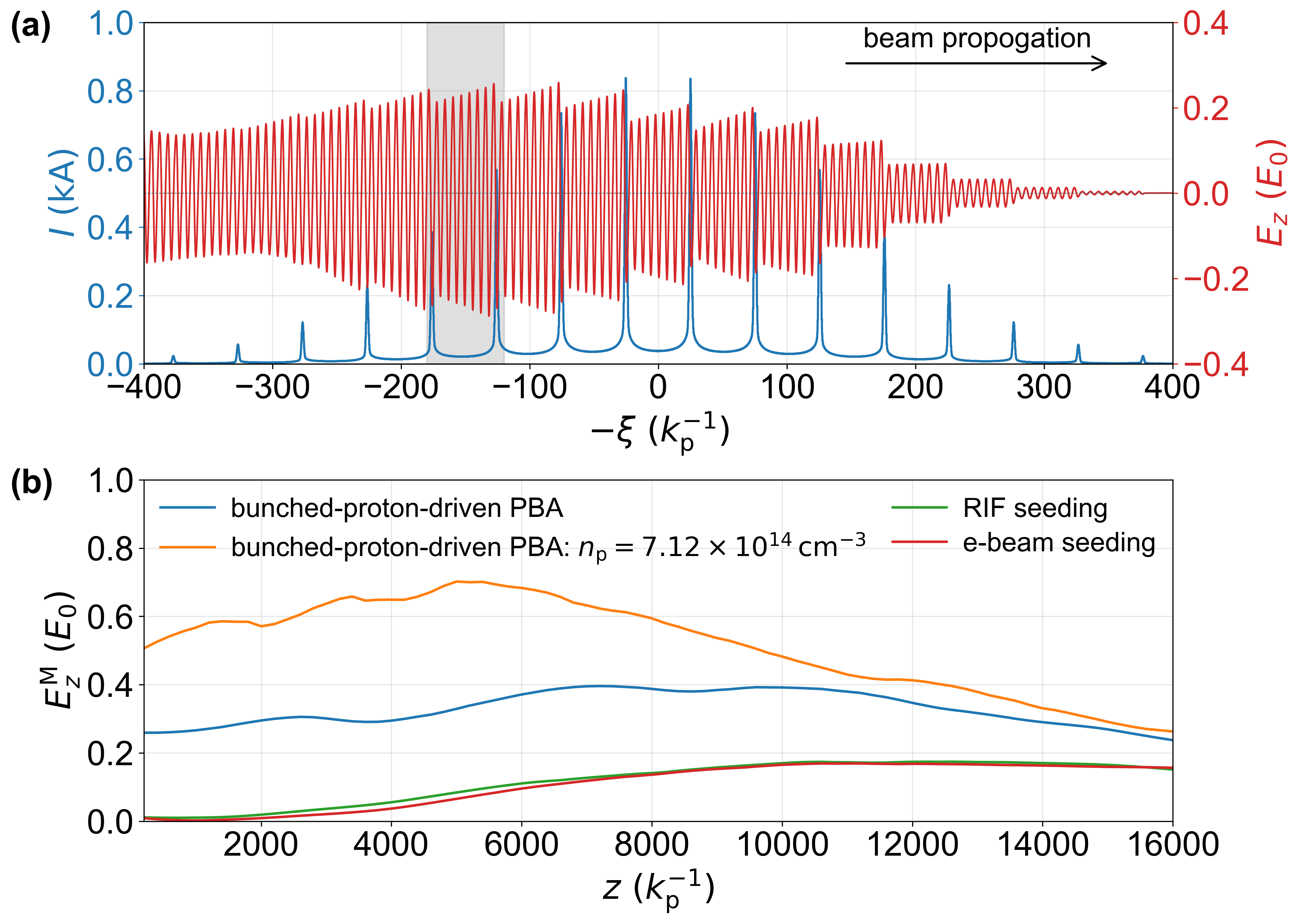}
\caption{\label{fig:2} PIC simulations of bunched-proton-driven PBA. (a) Current profile (blue) and on-axis wakefield $E_z$ (red) at the plasma entrance. (b) Evolution of the maximum wakefield for the bunched-proton-driven PBA at two different densities (blue and orange), as well as for the RIF (green) and e-beam seeding (red) cases. A low energy (18 MeV) e-beam with $n_\mathrm{e}=0.06n_\mathrm{p}, L_\mathrm{e}=1.0k_p^{-1}$ and $\sigma_{r,\mathrm{e}} = 0.4k_p^{-1}$ is used in the e-beam seeding case \cite{verra2021seeding}. Note that $k_\mathrm{p}$ and $E_0$ are defined by the background plasma density in each case.}
\end{figure}

We use the quasi-static PIC code LCODE \cite{PhysRevSTAB.6.061301, SOSEDKIN2016350} in cylindrical geometry to study bunched-proton-driven PBA \cite{supplement}. As shown by the blue curve in Fig.~\ref{fig:2}(a), the bunching process compresses $\sim 40\%$ of the beam charge into sharp current spikes with a full width at half maximum (FWHM) of $d\approx 1.86 k_\mathrm{p}^{-1}$, boosting the peak current from $0.08$ to $0.81\,\mathrm{kA}$. Because the spikes are separated by an integer multiple of the plasma wavelength ($8\lambda_\mathrm{p}$), linear wakefield theory predicts a stepwise growth of $E_z$ behind each successive spike \cite{RevModPhys.81.1229}. However, as illustrated in Fig.~\ref{fig:2}(a), coherent wakefield superposition occurs primarily near the beam front ($-k_\mathrm{p}\xi\gtrsim 100$). Farther back, due to the nonlinear phase shift of the plasma wave, $E_z$ decreases between adjacent spikes and the amplitude increment after each spike gradually diminishes (see details in the Supplemental Material \cite{supplement}). While previous studies have explored electron-beam pulse train generation \cite{PhysRevLett.101.054801} and wakefield excitation by pulse trains with varying durations and spacings \cite{UmstadterPhysRevLett.72.1224, Verra25PRE}, here we focus on the self-consistent, long-distance evolution of a harmonically prebunched proton driver.

Figure~\ref{fig:2}(b) shows the evolution of the maximum wakefield amplitude $E_z^\mathrm{M}$ for the proposed scheme, benchmarked against the RIF and e-beam seeding cases. In both seeding scenarios, $E_z^\mathrm{M}$ grows from an initial seed of $\sim 0.01 E_0$ and saturates near $z=1.1\times 10^4 k_\mathrm{p}^{-1}\,(5.5\,\mathrm{m})$ at $E_z^\mathrm{M}\approx 0.18 E_0$, where $E_0=m_\mathrm{e}c\omega_\mathrm{p}/e\approx 1\,\mathrm{GV/m}$ for $n_\mathrm{p}=1.14\times 10^{14}\,\mathrm{cm^{-3}}$. In contrast, the proposed scheme initiates with an intense wakefield of $E_z^\mathrm{M}=0.26 E_0$, already surpassing the saturation levels of the seeded cases. This strong initial wake directly drives self-modulation and sustained wakefield growth, reaching a peak of $0.4 E_0$ around $z=7000 k_\mathrm{p}^{-1}\,(3.5\,\mathrm{m})$. The post-saturation decay of the wakefield can be effectively mitigated by implementing a proper plasma density up-step to freeze the proton bunch structure \cite{Lotov2011PoP, Calwell2011PoP}.

The enhanced saturated wakefield in the proposed scheme originates from the significantly higher retention of drive protons. To quantify the combined transverse and longitudinal contributions of the driver to wake excitation, we define an effective retained proton number: $N_\mathrm{eff}(z) = \left|\int f(\xi,r;z)e^{ik_\mathrm{p}\xi}K_0(k_\mathrm{p}r)\mathrm{d}\xi\mathrm{d}r\right|$. Here, $K_0$ is the zeroth-order modified Bessel function of the second kind, characterizing the transverse wakefield kernel in linear theory \cite{Baistrukov_2022_PPCF}. Across all simulated cases, the evolution of $N_\mathrm{eff}$ closely tracks that of $E_z^\mathrm{M}$. At their respective saturation points, the proposed scheme retains $N_\mathrm{eff} \approx 0.5N_0$ at $z=7000 k_\mathrm{p}^{-1}$, substantially exceeding the $N_\mathrm{eff} \approx 0.1N_0$ preserved in both the RIF and e-beam seeding cases at $z=1.1\times 10^4 k_\mathrm{p}^{-1}$. Furthermore, we examined the $E_z^\mathrm{M}$ evolution under slight deviations of $n_\mathrm{p}$ from its design value for $m=8$ (see the Supplemental Material \cite{supplement}); a slight density increase compensates for nonlinear phase shifts and further optimizes the peak $E_z^\mathrm{M}$.

The bunched-proton-driven PBA regime can also operate at higher plasma densities to achieve higher accelerating gradients. For instance, setting $n_\mathrm{p}=7.12\times 10^{14}\,\mathrm{cm^{-3}}$ and $(A,B)=(60,0.0185)$ yields a spike spacing of $20\lambda_\mathrm{p}$, with $k_\mathrm{p}d\approx 4.65$ and $k_\mathrm{p}\sigma_r=1$. As shown in Fig.~\ref{fig:2}(b), $E_z^\mathrm{M}$ grows from $0.5 E_0$ ($1.3\,\mathrm{GV/m}$) initially to $0.7 E_0$ ($1.7\,\mathrm{GV/m}$) at $z=5000 k_\mathrm{p}^{-1}\,(1\,\mathrm{m})$. Further increasing $n_\mathrm{p}$ would drive $k_\mathrm{p}\sigma_r>1$, entering a parameter space prone to the filamentation instability \cite{PhysRevE.109.055203}.

\begin{figure}[htbp]
\includegraphics[width=1.0\linewidth]{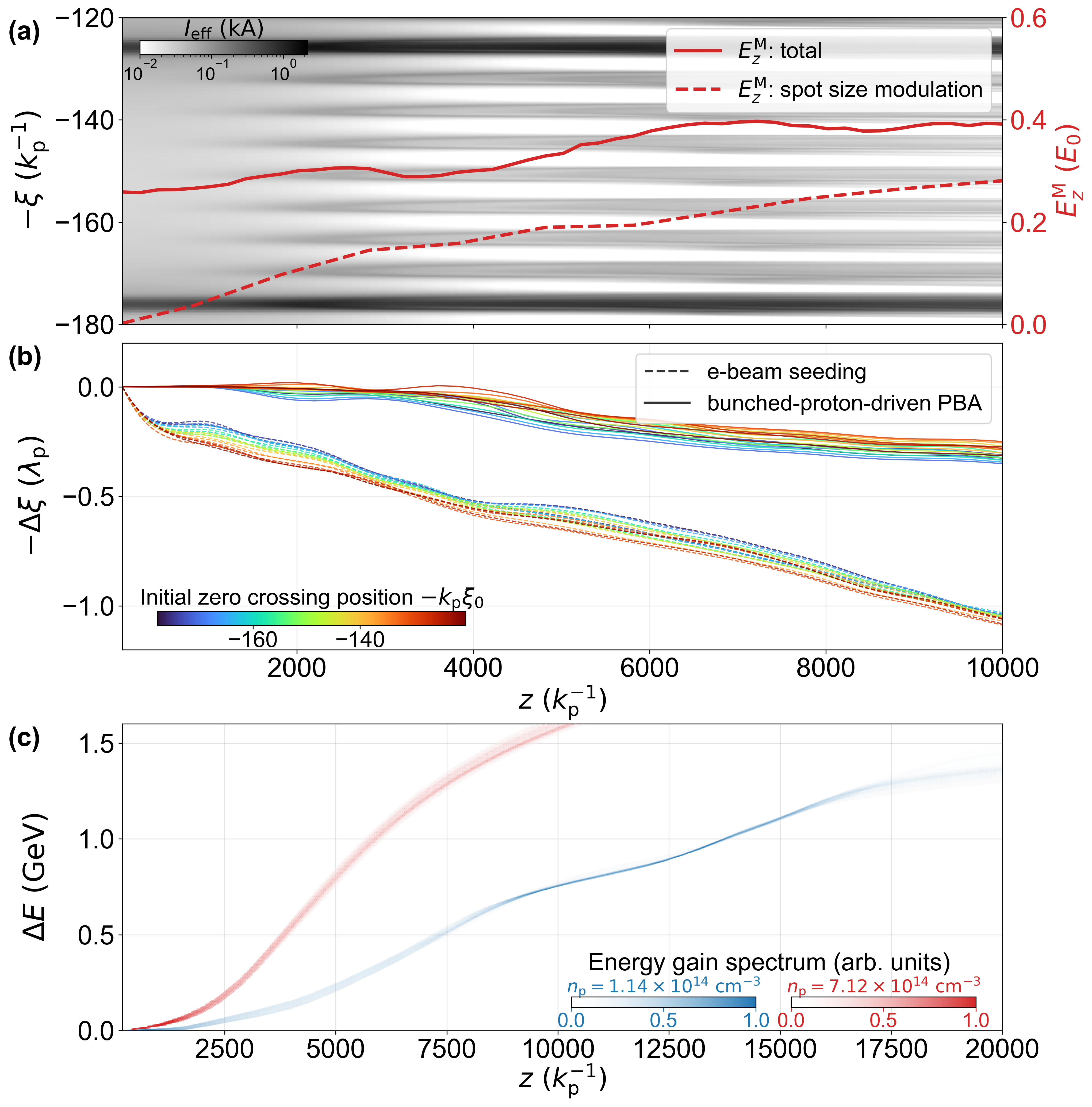}
\caption{\label{fig:3} Wakefield dynamics in the bunched-proton-driven PBA. (a) Evolution of the current profile weighted with $K_0(k_\mathrm{p}r)$ in the range $120<k_\mathrm{p}\xi<180$. The solid and dashed lines represent the total $E_z^\mathrm{M}$ and the contribution from the spot size modulation, respectively. (b) Phase slippage of the wakefield in the bunched-proton-driven PBA (solid curves) and the e-beam seeding case (dashed curves). The color of each curve indicates the initial longitudinal position of the corresponding zero crossing. (c) Energy gain of a test electron beam [initially placed at $k_\mathrm{p}\xi=164.45$ ($n_\mathrm{p}=1.14\times 10^{14}\,\centi\meter^{-3}$) and -181.05 ($n_\mathrm{p}=7.12\times 10^{14}\,\centi\meter^{-3}$), each with equal transverse and longitudinal sizes of $0.1k_\mathrm{p}^{-1}$]. Note that $k_\mathrm{p}$ is defined by the background plasma density in each case.}
\end{figure}

In SM-PWFA, the evolution of the proton beam can be divided into three stages based on the amplitude of the total wakefield $E_z$ relative to the initial seed field $E^\mathrm{s}_z$ \cite{PhysRevLett.107.145002, PhysRevLett.107.145003}. In the initial stage, the seed field dominates ($E_z / E^\mathrm{s}_z \approx 1$) and the wake phase velocity equals that of the seed (the proton beam in the RIF case or the seed e-beam) and is close to the speed of light. Subsequently, periodic focusing and defocusing from the seeded wakefield drives the instability. During this stage, the phase velocity of the wakefield drops significantly below the speed of light \cite{PhysRevLett.107.145002, PhysRevLett.107.145003}. In the final stage, the self-modulation saturates, and the beam forms a quasi-stable bunch train if a proper density step is used \cite{Lotov2011PoP,Calwell2011PoP}. Consequently, although the driver continues to evolve, the phase velocity of the wakefield once again approaches that of the proton beam. The backward phase slip accumulated during the second stage causes severe dephasing between any injected electrons and the wake. This necessitates injecting electrons only during the final stage, typically via side-injection \cite{PhysRevLett.107.145003, adli2018acceleration} or a two-stage approach (modulation and acceleration stages) \cite{PhysRevLett.107.145002, gschwendtner2022awakerun2programme}.

In the bunched-proton-driven PBA, the initial wakefield is an order of magnitude higher than in the RIF and e-beam seeding cases and already comparable to the saturated value, thereby bypassing the instability stage. Figure~\ref{fig:3}(a) presents the evolution of the effective current profile weighted by $K_0(k_\mathrm{p}r)$ in the proposed scheme. Without loss of generality, we focus on a specific segment around $\xi=\sigma_{z}$ containing two current spikes [shaded region in Fig.~\ref{fig:2}(a)]. Initially, only the current spikes with $8\lambda_\mathrm{p}$ separation formed during the bunching process are present. As the self-modulation occurs, current spikes with $\lambda_\mathrm{p}$ separation gradually appear and grow in between the spikes where the current is initially much lower. To isolate their respective contributions to the wakefield, the field driven solely by spot-size modulation is shown by the dashed line, while the solid line represents the total field (the difference originating from the initial spikes).

Figure~\ref{fig:3}(b) presents the evolution of the phase slippage of the wakefield, which is quantified by tracking the longitudinal displacement of the zero crossings of the on-axis $E_z$. In the proposed scheme, during the initial stage, the phase of the wakefield is dominated by the wakefield excited by the initial current spikes and there is no backward slippage. As the wakefield grows due to the modulation of the current in between the spikes, it slips backward with a total shift of $\mathord{\sim}0.25\lambda_\mathrm{p}$ at $z\approx9000k_\mathrm{p}^{-1}$. The self-modulation eventually saturates and the wakefield no longer slips backward.

The phase slippage in the e-beam seeding scheme is indicated by the dashed lines for comparison. In the first stage ($z \lesssim 300\,k_\mathrm{p}^{-1}$), the phase follows the motion of the seed e-beam, which slips backward due to head erosion. The evolution rapidly enters the subsequent stages and the phase slips backward continuously. At $z=10^4\,k_\mathrm{p}^{-1}$, the accumulated backward slippage is $\mathord{\sim}\lambda_\mathrm{p}$, with the trend indicating continued growth.

Figure~\ref{fig:3}(c) shows the energy gain of a test electron beam. For illustration, the electron beam is initially positioned near the boundary between the accelerating and decelerating phases, thus experiencing negligible acceleration during the first stage. For $1500\,k_\mathrm{p}^{-1}\lesssim z \lesssim 9000\,k_\mathrm{p}^{-1}$, the phase slippage of the wakefield gradually moves the electrons into a stronger accelerating region, where the field temporarily exceeds $0.2E_0$ around $z=7500\,k_\mathrm{p}^{-1}$. Once the phase velocity of the wakefield approaches that of the proton beam at $z\approx10^4\,k_\mathrm{p}^{-1}$, the electrons become phase-locked and are continuously accelerated. The limited final energy gain is due to the reduction in the accelerating field. This limitation can be resolved by employing a proper density up-step \cite{Lotov2011PoP,Calwell2011PoP}, which will be explored in future work.

For the high plasma density considered in Fig.~\ref{fig:2}(b), a test electron beam gains $1.6\,\mathrm{GeV}$ over a $2\text{--}\mathrm{m}$-long plasma, corresponding to an average accelerating gradient four times that achieved in the AWAKE experiment at a comparable density \cite{adli2018acceleration}.

\begin{figure}[htbp]
\includegraphics[width=1.0\linewidth]{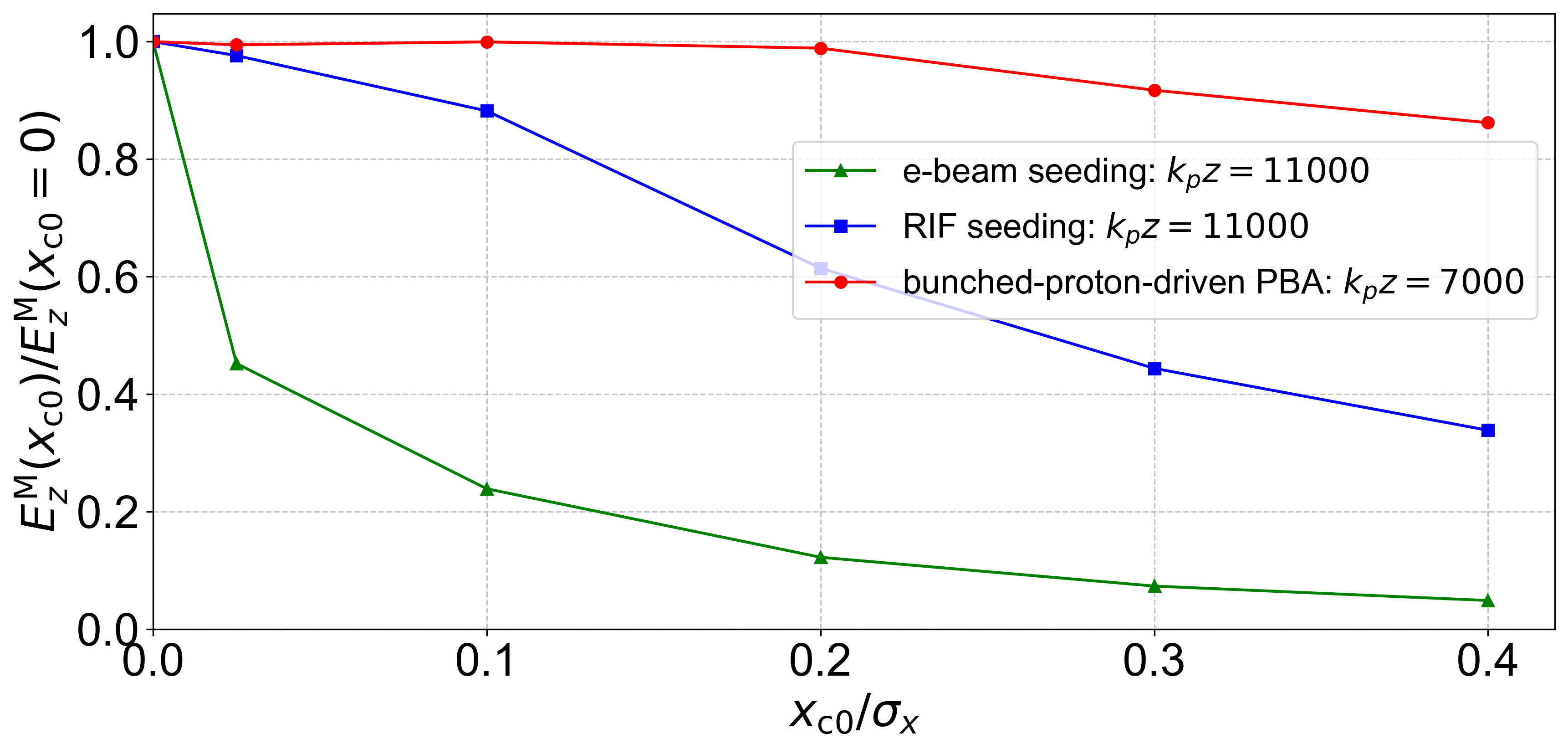}
\caption{\label{fig:HI} Reduction of $E_z^\mathrm{M}$ under different hosing seed amplitudes for the RIF and e-beam seeding cases (at $z=1.1\times 10^4\,k_\mathrm{p}^{-1}$) and the bunched-proton-driven PBA (at $z=7000\,k_\mathrm{p}^{-1}$). }
\end{figure}

In SM-PWFA, the HI develops with a similar growth rate as SMI, which can amplify transverse oscillation of the proton beam's centroid, destroying the acceleration structure and limiting energy gain \cite{PhysRevE.86.026402}. However, the bunched-proton-driven PBA excites a large initial wakefield and rapidly drives the self-modulation to saturation, effectively suppressing the HI before it can develop \cite{PhysRevLett.112.205001}. We use the 3D PIC code QuickPIC \cite{QuickPIC2006,An2013QuickPIC} to study the tolerance to the HI seed for the RIF seeding, e-beam seeding, and the proposed scheme. The bunch length is reduced to $\sigma_z=60\,k_\mathrm{p}^{-1}$ to save computational cost. We show the decrease of $E_z^\mathrm{M}$ in Fig. \ref{fig:HI} under an initial hosing seed as $x_\mathrm{c}(\xi)=x_\mathrm{c0}\sin(k_\mathrm{p}\xi)$, where $x_\mathrm{c}$ is the beam centroid deviation. For $x_\mathrm{c0}=0.4\sigma_r$, $E_z^\mathrm{M}$ in the proposed scheme retains $85\%$ of its unperturbed value, whereas it drops to $35\%$ in the RIF case. The e-beam seeding case is much more susceptible to the hosing seed. 

The proposed scheme can be extended to other proton and heavy-ion facilities (e.g., HIAF \cite{li2025numericalinvestigationsheavyion,li2025numericalsimulationselectronacceleration}, FAIR, J-PARC, and Fermilab Accelerator Complex) exploring long-beam-driven PBA. With beam energies of tens of GeVs, millimeter-scale spot sizes, and low densities, these machines require lower plasma densities than AWAKE. In this parameter regime, the seed field from RIF is weak, demanding plasma channels tens of meters long for the SMI to reach saturation. The proposed bunching scheme utilizing X-band cavities can bunch these beams nearly completely when the plasma frequency matches the RF frequency, offering a far more effective route to study long-beam-driven PBA. Furthermore, the technical requirements on the RF cavities and chicane magnets are substantially relaxed owing to the lower beam energies.

In conclusion, we have proposed a proton-driven PBA scheme based on longitudinal prebunching of a long proton beam via an RF cavity and a magnetic chicane. A large energy modulation significantly relaxes the requirements on the magnetic chicane and enhances the bunching factor at high harmonics. Compared with seeding schemes, the bunched-proton-driven PBA achieves a substantially higher accelerating gradient and a wake phase velocity closer to the speed of light, enabling ${\sim}\mathrm{GV/m}$ acceleration of an injected electron beam in the high-density case. Importantly, the scheme exhibits robust tolerance to large hosing seeds, thereby opening up promising avenues for achieving high energy gains in proton-driven PBA.

\begin{acknowledgments}
We would like to thank Jiahang Shao for helpful discussions on RF acceleration structures. This work was supported by the Fundamental and Interdisciplinary Disciplines Breakthrough Plan of the Ministry of Education of China-JYB2025XDXM204, the National Natural Science Foundation of China (NSFC) (No. 12375147), the National Grand Instrument Project (No. 2019YFF01014400), Guangdong Provincial Science and Technology Plan Project (2021B0909050006), the Fundamental Research Funds for the Central Universities, Peking University. W. B. M. supported by DOE grants DE-SC0010064:0011 and DE-SC0025612, and by UCLA. The simulations were supported by the High-performance Computing Platform of Peking University and the resources of the National Energy Research Scientific Computing Center (NERSC), a Department of Energy User Facility using NERSC award HEP-ERCAPmp113.
\end{acknowledgments}



\bibliography{refs_xinlu}

\begin{thebibliography}{54}%
\makeatletter
\providecommand \@ifxundefined [1]{%
 \@ifx{#1\undefined}
}%
\providecommand \@ifnum [1]{%
 \ifnum #1\expandafter \@firstoftwo
 \else \expandafter \@secondoftwo
 \fi
}%
\providecommand \@ifx [1]{%
 \ifx #1\expandafter \@firstoftwo
 \else \expandafter \@secondoftwo
 \fi
}%
\providecommand \natexlab [1]{#1}%
\providecommand \enquote  [1]{``#1''}%
\providecommand \bibnamefont  [1]{#1}%
\providecommand \bibfnamefont [1]{#1}%
\providecommand \citenamefont [1]{#1}%
\providecommand \href@noop [0]{\@secondoftwo}%
\providecommand \href [0]{\begingroup \@sanitize@url \@href}%
\providecommand \@href[1]{\@@startlink{#1}\@@href}%
\providecommand \@@href[1]{\endgroup#1\@@endlink}%
\providecommand \@sanitize@url [0]{\catcode `\\12\catcode `\$12\catcode
  `\&12\catcode `\#12\catcode `\^12\catcode `\_12\catcode `\%12\relax}%
\providecommand \@@startlink[1]{}%
\providecommand \@@endlink[0]{}%
\providecommand \url  [0]{\begingroup\@sanitize@url \@url }%
\providecommand \@url [1]{\endgroup\@href {#1}{\urlprefix }}%
\providecommand \urlprefix  [0]{URL }%
\providecommand \Eprint [0]{\href }%
\providecommand \doibase [0]{https://doi.org/}%
\providecommand \selectlanguage [0]{\@gobble}%
\providecommand \bibinfo  [0]{\@secondoftwo}%
\providecommand \bibfield  [0]{\@secondoftwo}%
\providecommand \translation [1]{[#1]}%
\providecommand \BibitemOpen [0]{}%
\providecommand \bibitemStop [0]{}%
\providecommand \bibitemNoStop [0]{.\EOS\space}%
\providecommand \EOS [0]{\spacefactor3000\relax}%
\providecommand \BibitemShut  [1]{\csname bibitem#1\endcsname}%
\let\auto@bib@innerbib\@empty
\bibitem [{\citenamefont {Tajima}\ and\ \citenamefont
  {Dawson}(1979)}]{PhysRevLett.43.267}%
  \BibitemOpen
  \bibfield  {author} {\bibinfo {author} {\bibfnamefont {T.}~\bibnamefont
  {Tajima}}\ and\ \bibinfo {author} {\bibfnamefont {J.~M.}\ \bibnamefont
  {Dawson}},\ }\bibfield  {title} {\bibinfo {title} {{Laser Electron
  Accelerator}},\ }\href {https://doi.org/10.1103/PhysRevLett.43.267}
  {\bibfield  {journal} {\bibinfo  {journal} {Phys. Rev. Lett.}\ }\textbf
  {\bibinfo {volume} {43}},\ \bibinfo {pages} {267} (\bibinfo {year}
  {1979})}\BibitemShut {NoStop}%
\bibitem [{\citenamefont {Chen}\ \emph {et~al.}(1985)\citenamefont {Chen},
  \citenamefont {Dawson}, \citenamefont {Huff},\ and\ \citenamefont
  {Katsouleas}}]{chen1985acceleration}%
  \BibitemOpen
  \bibfield  {author} {\bibinfo {author} {\bibfnamefont {P.}~\bibnamefont
  {Chen}}, \bibinfo {author} {\bibfnamefont {J.}~\bibnamefont {Dawson}},
  \bibinfo {author} {\bibfnamefont {R.~W.}\ \bibnamefont {Huff}},\ and\
  \bibinfo {author} {\bibfnamefont {T.}~\bibnamefont {Katsouleas}},\ }\bibfield
   {title} {\bibinfo {title} {{Acceleration of electrons by the interaction of
  a bunched electron beam with a plasma}},\ }\href@noop {} {\bibfield
  {journal} {\bibinfo  {journal} {Physical Review Letters}\ }\textbf {\bibinfo
  {volume} {54}},\ \bibinfo {pages} {693} (\bibinfo {year} {1985})}\BibitemShut
  {NoStop}%
\bibitem [{\citenamefont {Adli}\ \emph {et~al.}(2013)\citenamefont {Adli},
  \citenamefont {Delahaye}, \citenamefont {Gessner}, \citenamefont {Hogan},
  \citenamefont {Raubenheimer}, \citenamefont {An}, \citenamefont {Joshi},\
  and\ \citenamefont {Mori}}]{adli2013beamdrivenplasmawakefieldlinear}%
  \BibitemOpen
  \bibfield  {author} {\bibinfo {author} {\bibfnamefont {E.}~\bibnamefont
  {Adli}}, \bibinfo {author} {\bibfnamefont {J.-P.}\ \bibnamefont {Delahaye}},
  \bibinfo {author} {\bibfnamefont {S.~J.}\ \bibnamefont {Gessner}}, \bibinfo
  {author} {\bibfnamefont {M.~J.}\ \bibnamefont {Hogan}}, \bibinfo {author}
  {\bibfnamefont {T.}~\bibnamefont {Raubenheimer}}, \bibinfo {author}
  {\bibfnamefont {W.}~\bibnamefont {An}}, \bibinfo {author} {\bibfnamefont
  {C.}~\bibnamefont {Joshi}},\ and\ \bibinfo {author} {\bibfnamefont
  {W.}~\bibnamefont {Mori}},\ }\href {https://arxiv.org/abs/1308.1145}
  {\bibinfo {title} {A beam driven plasma-wakefield linear collider: From higgs
  factory to multi-tev}} (\bibinfo {year} {2013}),\ \Eprint
  {https://arxiv.org/abs/1308.1145} {arXiv:1308.1145} \BibitemShut {NoStop}%
\bibitem [{\citenamefont {Caldwell}\ \emph {et~al.}(2025)\citenamefont
  {Caldwell}, \citenamefont {Farmer}, \citenamefont {Lopes}, \citenamefont
  {Pukhov}, \citenamefont {Willeke},\ and\ \citenamefont
  {Wilson}}]{caldwell2025protondrivenplasmawakefieldacceleration}%
  \BibitemOpen
  \bibfield  {author} {\bibinfo {author} {\bibfnamefont {A.}~\bibnamefont
  {Caldwell}}, \bibinfo {author} {\bibfnamefont {J.}~\bibnamefont {Farmer}},
  \bibinfo {author} {\bibfnamefont {N.}~\bibnamefont {Lopes}}, \bibinfo
  {author} {\bibfnamefont {A.}~\bibnamefont {Pukhov}}, \bibinfo {author}
  {\bibfnamefont {F.}~\bibnamefont {Willeke}},\ and\ \bibinfo {author}
  {\bibfnamefont {T.}~\bibnamefont {Wilson}},\ }\href
  {https://arxiv.org/abs/2503.21669} {\bibinfo {title} {Proton-driven plasma
  wakefield acceleration for future hep colliders}} (\bibinfo {year} {2025}),\
  \Eprint {https://arxiv.org/abs/2503.21669} {arXiv:2503.21669} \BibitemShut
  {NoStop}%
\bibitem [{\citenamefont {Blumenfeld}\ \emph {et~al.}(2007)\citenamefont
  {Blumenfeld}, \citenamefont {Clayton}, \citenamefont {Decker}, \citenamefont
  {Hogan}, \citenamefont {Huang}, \citenamefont {Ischebeck}, \citenamefont
  {Iverson}, \citenamefont {Joshi}, \citenamefont {Katsouleas}, \citenamefont
  {Kirby} \emph {et~al.}}]{blumenfeld2007energy}%
  \BibitemOpen
  \bibfield  {author} {\bibinfo {author} {\bibfnamefont {I.}~\bibnamefont
  {Blumenfeld}}, \bibinfo {author} {\bibfnamefont {C.~E.}\ \bibnamefont
  {Clayton}}, \bibinfo {author} {\bibfnamefont {F.-J.}\ \bibnamefont {Decker}},
  \bibinfo {author} {\bibfnamefont {M.~J.}\ \bibnamefont {Hogan}}, \bibinfo
  {author} {\bibfnamefont {C.}~\bibnamefont {Huang}}, \bibinfo {author}
  {\bibfnamefont {R.}~\bibnamefont {Ischebeck}}, \bibinfo {author}
  {\bibfnamefont {R.}~\bibnamefont {Iverson}}, \bibinfo {author} {\bibfnamefont
  {C.}~\bibnamefont {Joshi}}, \bibinfo {author} {\bibfnamefont
  {T.}~\bibnamefont {Katsouleas}}, \bibinfo {author} {\bibfnamefont
  {N.}~\bibnamefont {Kirby}}, \emph {et~al.},\ }\bibfield  {title} {\bibinfo
  {title} {{Energy doubling of 42 $\text{GeV}$ electrons in a metre-scale
  plasma wakefield accelerator}},\ }\href {https://doi.org/10.1038/nature05538}
  {\bibfield  {journal} {\bibinfo  {journal} {Nature}\ }\textbf {\bibinfo
  {volume} {445}},\ \bibinfo {pages} {741} (\bibinfo {year}
  {2007})}\BibitemShut {NoStop}%
\bibitem [{\citenamefont {Litos}\ \emph {et~al.}(2014)\citenamefont {Litos},
  \citenamefont {Adli}, \citenamefont {An}, \citenamefont {Clarke},
  \citenamefont {Clayton}, \citenamefont {Corde}, \citenamefont {Delahaye},
  \citenamefont {England}, \citenamefont {Fisher}, \citenamefont {Frederico}
  \emph {et~al.}}]{litos2014high}%
  \BibitemOpen
  \bibfield  {author} {\bibinfo {author} {\bibfnamefont {M.}~\bibnamefont
  {Litos}}, \bibinfo {author} {\bibfnamefont {E.}~\bibnamefont {Adli}},
  \bibinfo {author} {\bibfnamefont {W.}~\bibnamefont {An}}, \bibinfo {author}
  {\bibfnamefont {C.}~\bibnamefont {Clarke}}, \bibinfo {author} {\bibfnamefont
  {C.}~\bibnamefont {Clayton}}, \bibinfo {author} {\bibfnamefont
  {S.}~\bibnamefont {Corde}}, \bibinfo {author} {\bibfnamefont
  {J.}~\bibnamefont {Delahaye}}, \bibinfo {author} {\bibfnamefont
  {R.}~\bibnamefont {England}}, \bibinfo {author} {\bibfnamefont
  {A.}~\bibnamefont {Fisher}}, \bibinfo {author} {\bibfnamefont
  {J.}~\bibnamefont {Frederico}}, \emph {et~al.},\ }\bibfield  {title}
  {\bibinfo {title} {{High-efficiency acceleration of an electron beam in a
  plasma wakefield accelerator}},\ }\href {https://doi.org/10.1038/nature13882}
  {\bibfield  {journal} {\bibinfo  {journal} {Nature}\ }\textbf {\bibinfo
  {volume} {515}},\ \bibinfo {pages} {92} (\bibinfo {year} {2014})}\BibitemShut
  {NoStop}%
\bibitem [{\citenamefont {Aniculaesei}\ \emph {et~al.}(2024)\citenamefont
  {Aniculaesei}, \citenamefont {Ha}, \citenamefont {Yoffe}, \citenamefont
  {Labun}, \citenamefont {Milton}, \citenamefont {McCary}, \citenamefont
  {Spinks}, \citenamefont {Quevedo}, \citenamefont {Labun}, \citenamefont
  {Sain} \emph {et~al.}}]{aniculaesei2024acceleration}%
  \BibitemOpen
  \bibfield  {author} {\bibinfo {author} {\bibfnamefont {C.}~\bibnamefont
  {Aniculaesei}}, \bibinfo {author} {\bibfnamefont {T.}~\bibnamefont {Ha}},
  \bibinfo {author} {\bibfnamefont {S.}~\bibnamefont {Yoffe}}, \bibinfo
  {author} {\bibfnamefont {L.}~\bibnamefont {Labun}}, \bibinfo {author}
  {\bibfnamefont {S.}~\bibnamefont {Milton}}, \bibinfo {author} {\bibfnamefont
  {E.}~\bibnamefont {McCary}}, \bibinfo {author} {\bibfnamefont {M.~M.}\
  \bibnamefont {Spinks}}, \bibinfo {author} {\bibfnamefont {H.~J.}\
  \bibnamefont {Quevedo}}, \bibinfo {author} {\bibfnamefont {O.~Z.}\
  \bibnamefont {Labun}}, \bibinfo {author} {\bibfnamefont {R.}~\bibnamefont
  {Sain}}, \emph {et~al.},\ }\bibfield  {title} {\bibinfo {title} {The
  acceleration of a high-charge electron bunch to 10 gev in a 10-cm
  nanoparticle-assisted wakefield accelerator},\ }\href@noop {} {\bibfield
  {journal} {\bibinfo  {journal} {Matter and Radiation at Extremes}\ }\textbf
  {\bibinfo {volume} {9}} (\bibinfo {year} {2024})}\BibitemShut {NoStop}%
\bibitem [{\citenamefont {Picksley}\ \emph {et~al.}(2024)\citenamefont
  {Picksley}, \citenamefont {Stackhouse}, \citenamefont {Benedetti},
  \citenamefont {Nakamura}, \citenamefont {Tsai}, \citenamefont {Li},
  \citenamefont {Miao}, \citenamefont {Shrock}, \citenamefont {Rockafellow},
  \citenamefont {Milchberg}, \citenamefont {Schroeder}, \citenamefont {van
  Tilborg}, \citenamefont {Esarey}, \citenamefont {Geddes},\ and\ \citenamefont
  {Gonsalves}}]{PhysRevLett.133.255001}%
  \BibitemOpen
  \bibfield  {author} {\bibinfo {author} {\bibfnamefont {A.}~\bibnamefont
  {Picksley}}, \bibinfo {author} {\bibfnamefont {J.}~\bibnamefont
  {Stackhouse}}, \bibinfo {author} {\bibfnamefont {C.}~\bibnamefont
  {Benedetti}}, \bibinfo {author} {\bibfnamefont {K.}~\bibnamefont {Nakamura}},
  \bibinfo {author} {\bibfnamefont {H.~E.}\ \bibnamefont {Tsai}}, \bibinfo
  {author} {\bibfnamefont {R.}~\bibnamefont {Li}}, \bibinfo {author}
  {\bibfnamefont {B.}~\bibnamefont {Miao}}, \bibinfo {author} {\bibfnamefont
  {J.~E.}\ \bibnamefont {Shrock}}, \bibinfo {author} {\bibfnamefont
  {E.}~\bibnamefont {Rockafellow}}, \bibinfo {author} {\bibfnamefont {H.~M.}\
  \bibnamefont {Milchberg}}, \bibinfo {author} {\bibfnamefont {C.~B.}\
  \bibnamefont {Schroeder}}, \bibinfo {author} {\bibfnamefont {J.}~\bibnamefont
  {van Tilborg}}, \bibinfo {author} {\bibfnamefont {E.}~\bibnamefont {Esarey}},
  \bibinfo {author} {\bibfnamefont {C.~G.~R.}\ \bibnamefont {Geddes}},\ and\
  \bibinfo {author} {\bibfnamefont {A.~J.}\ \bibnamefont {Gonsalves}},\
  }\bibfield  {title} {\bibinfo {title} {Matched guiding and controlled
  injection in dark-current-free, 10-gev-class, channel-guided laser-plasma
  accelerators},\ }\href {https://doi.org/10.1103/PhysRevLett.133.255001}
  {\bibfield  {journal} {\bibinfo  {journal} {Phys. Rev. Lett.}\ }\textbf
  {\bibinfo {volume} {133}},\ \bibinfo {pages} {255001} (\bibinfo {year}
  {2024})}\BibitemShut {NoStop}%
\bibitem [{\citenamefont {Adli}\ \emph {et~al.}(2018)\citenamefont {Adli},
  \citenamefont {Ahuja}, \citenamefont {Apsimon}, \citenamefont {Apsimon},
  \citenamefont {Bachmann}, \citenamefont {Barrientos}, \citenamefont {Batsch},
  \citenamefont {Bauche}, \citenamefont {Olsen}, \citenamefont {Bernardini}
  \emph {et~al.}}]{adli2018acceleration}%
  \BibitemOpen
  \bibfield  {author} {\bibinfo {author} {\bibfnamefont {E.}~\bibnamefont
  {Adli}}, \bibinfo {author} {\bibfnamefont {A.}~\bibnamefont {Ahuja}},
  \bibinfo {author} {\bibfnamefont {O.}~\bibnamefont {Apsimon}}, \bibinfo
  {author} {\bibfnamefont {R.}~\bibnamefont {Apsimon}}, \bibinfo {author}
  {\bibfnamefont {A.-M.}\ \bibnamefont {Bachmann}}, \bibinfo {author}
  {\bibfnamefont {D.}~\bibnamefont {Barrientos}}, \bibinfo {author}
  {\bibfnamefont {F.}~\bibnamefont {Batsch}}, \bibinfo {author} {\bibfnamefont
  {J.}~\bibnamefont {Bauche}}, \bibinfo {author} {\bibfnamefont {V.~B.}\
  \bibnamefont {Olsen}}, \bibinfo {author} {\bibfnamefont {M.}~\bibnamefont
  {Bernardini}}, \emph {et~al.},\ }\bibfield  {title} {\bibinfo {title}
  {{Acceleration of electrons in the plasma wakefield of a proton bunch}},\
  }\href {https://doi.org/10.1038/s41586-018-0485-4} {\bibfield  {journal}
  {\bibinfo  {journal} {Nature}\ }\textbf {\bibinfo {volume} {561}},\ \bibinfo
  {pages} {363} (\bibinfo {year} {2018})}\BibitemShut {NoStop}%
\bibitem [{\citenamefont {Kumar}\ \emph {et~al.}(2010)\citenamefont {Kumar},
  \citenamefont {Pukhov},\ and\ \citenamefont
  {Lotov}}]{PhysRevLett.104.255003}%
  \BibitemOpen
  \bibfield  {author} {\bibinfo {author} {\bibfnamefont {N.}~\bibnamefont
  {Kumar}}, \bibinfo {author} {\bibfnamefont {A.}~\bibnamefont {Pukhov}},\ and\
  \bibinfo {author} {\bibfnamefont {K.}~\bibnamefont {Lotov}},\ }\bibfield
  {title} {\bibinfo {title} {Self-modulation instability of a long proton bunch
  in plasmas},\ }\href {https://doi.org/10.1103/PhysRevLett.104.255003}
  {\bibfield  {journal} {\bibinfo  {journal} {Phys. Rev. Lett.}\ }\textbf
  {\bibinfo {volume} {104}},\ \bibinfo {pages} {255003} (\bibinfo {year}
  {2010})}\BibitemShut {NoStop}%
\bibitem [{\citenamefont {Lotov}(2011)}]{Lotov2011PoP}%
  \BibitemOpen
  \bibfield  {author} {\bibinfo {author} {\bibfnamefont {K.~V.}\ \bibnamefont
  {Lotov}},\ }\bibfield  {title} {\bibinfo {title} {Controlled self-modulation
  of high energy beams in a plasma},\ }\href
  {https://doi.org/10.1063/1.3558697} {\bibfield  {journal} {\bibinfo
  {journal} {Physics of Plasmas}\ }\textbf {\bibinfo {volume} {18}},\ \bibinfo
  {pages} {024501} (\bibinfo {year} {2011})}\BibitemShut {NoStop}%
\bibitem [{\citenamefont {Caldwell}\ and\ \citenamefont
  {Lotov}(2011)}]{Calwell2011PoP}%
  \BibitemOpen
  \bibfield  {author} {\bibinfo {author} {\bibfnamefont {A.}~\bibnamefont
  {Caldwell}}\ and\ \bibinfo {author} {\bibfnamefont {K.~V.}\ \bibnamefont
  {Lotov}},\ }\bibfield  {title} {\bibinfo {title} {Plasma wakefield
  acceleration with a modulated proton bunch},\ }\href
  {https://doi.org/10.1063/1.3641973} {\bibfield  {journal} {\bibinfo
  {journal} {Physics of Plasmas}\ }\textbf {\bibinfo {volume} {18}},\ \bibinfo
  {pages} {103101} (\bibinfo {year} {2011})}\BibitemShut {NoStop}%
\bibitem [{\citenamefont {Schroeder}\ \emph {et~al.}(2011)\citenamefont
  {Schroeder}, \citenamefont {Benedetti}, \citenamefont {Esarey}, \citenamefont
  {Gr\"uner},\ and\ \citenamefont {Leemans}}]{PhysRevLett.107.145002}%
  \BibitemOpen
  \bibfield  {author} {\bibinfo {author} {\bibfnamefont {C.~B.}\ \bibnamefont
  {Schroeder}}, \bibinfo {author} {\bibfnamefont {C.}~\bibnamefont
  {Benedetti}}, \bibinfo {author} {\bibfnamefont {E.}~\bibnamefont {Esarey}},
  \bibinfo {author} {\bibfnamefont {F.~J.}\ \bibnamefont {Gr\"uner}},\ and\
  \bibinfo {author} {\bibfnamefont {W.~P.}\ \bibnamefont {Leemans}},\
  }\bibfield  {title} {\bibinfo {title} {Growth and phase velocity of
  self-modulated beam-driven plasma waves},\ }\href
  {https://doi.org/10.1103/PhysRevLett.107.145002} {\bibfield  {journal}
  {\bibinfo  {journal} {Phys. Rev. Lett.}\ }\textbf {\bibinfo {volume} {107}},\
  \bibinfo {pages} {145002} (\bibinfo {year} {2011})}\BibitemShut {NoStop}%
\bibitem [{\citenamefont {Pukhov}\ \emph {et~al.}(2011)\citenamefont {Pukhov},
  \citenamefont {Kumar}, \citenamefont {T\"uckmantel}, \citenamefont
  {Upadhyay}, \citenamefont {Lotov}, \citenamefont {Muggli}, \citenamefont
  {Khudik}, \citenamefont {Siemon},\ and\ \citenamefont
  {Shvets}}]{PhysRevLett.107.145003}%
  \BibitemOpen
  \bibfield  {author} {\bibinfo {author} {\bibfnamefont {A.}~\bibnamefont
  {Pukhov}}, \bibinfo {author} {\bibfnamefont {N.}~\bibnamefont {Kumar}},
  \bibinfo {author} {\bibfnamefont {T.}~\bibnamefont {T\"uckmantel}}, \bibinfo
  {author} {\bibfnamefont {A.}~\bibnamefont {Upadhyay}}, \bibinfo {author}
  {\bibfnamefont {K.}~\bibnamefont {Lotov}}, \bibinfo {author} {\bibfnamefont
  {P.}~\bibnamefont {Muggli}}, \bibinfo {author} {\bibfnamefont
  {V.}~\bibnamefont {Khudik}}, \bibinfo {author} {\bibfnamefont
  {C.}~\bibnamefont {Siemon}},\ and\ \bibinfo {author} {\bibfnamefont
  {G.}~\bibnamefont {Shvets}},\ }\bibfield  {title} {\bibinfo {title} {Phase
  velocity and particle injection in a self-modulated proton-driven plasma
  wakefield accelerator},\ }\href
  {https://doi.org/10.1103/PhysRevLett.107.145003} {\bibfield  {journal}
  {\bibinfo  {journal} {Phys. Rev. Lett.}\ }\textbf {\bibinfo {volume} {107}},\
  \bibinfo {pages} {145003} (\bibinfo {year} {2011})}\BibitemShut {NoStop}%
\bibitem [{\citenamefont {Vieira}\ \emph {et~al.}(2012)\citenamefont {Vieira},
  \citenamefont {Fang}, \citenamefont {Mori}, \citenamefont {Silva},\ and\
  \citenamefont {Muggli}}]{Vieira2012PoP}%
  \BibitemOpen
  \bibfield  {author} {\bibinfo {author} {\bibfnamefont {J.}~\bibnamefont
  {Vieira}}, \bibinfo {author} {\bibfnamefont {Y.}~\bibnamefont {Fang}},
  \bibinfo {author} {\bibfnamefont {W.~B.}\ \bibnamefont {Mori}}, \bibinfo
  {author} {\bibfnamefont {L.~O.}\ \bibnamefont {Silva}},\ and\ \bibinfo
  {author} {\bibfnamefont {P.}~\bibnamefont {Muggli}},\ }\bibfield  {title}
  {\bibinfo {title} {Transverse self-modulation of ultra-relativistic lepton
  beams in the plasma wakefield accelerator},\ }\href
  {https://doi.org/10.1063/1.4725425} {\bibfield  {journal} {\bibinfo
  {journal} {Physics of Plasmas}\ }\textbf {\bibinfo {volume} {19}},\ \bibinfo
  {pages} {063105} (\bibinfo {year} {2012})}\BibitemShut {NoStop}%
\bibitem [{\citenamefont {Fang}\ \emph {et~al.}(2014)\citenamefont {Fang},
  \citenamefont {Yakimenko}, \citenamefont {Babzien}, \citenamefont {Fedurin},
  \citenamefont {Kusche}, \citenamefont {Malone}, \citenamefont {Vieira},
  \citenamefont {Mori},\ and\ \citenamefont {Muggli}}]{Fang2014}%
  \BibitemOpen
  \bibfield  {author} {\bibinfo {author} {\bibfnamefont {Y.}~\bibnamefont
  {Fang}}, \bibinfo {author} {\bibfnamefont {V.~E.}\ \bibnamefont {Yakimenko}},
  \bibinfo {author} {\bibfnamefont {M.}~\bibnamefont {Babzien}}, \bibinfo
  {author} {\bibfnamefont {M.}~\bibnamefont {Fedurin}}, \bibinfo {author}
  {\bibfnamefont {K.~P.}\ \bibnamefont {Kusche}}, \bibinfo {author}
  {\bibfnamefont {R.}~\bibnamefont {Malone}}, \bibinfo {author} {\bibfnamefont
  {J.}~\bibnamefont {Vieira}}, \bibinfo {author} {\bibfnamefont {W.~B.}\
  \bibnamefont {Mori}},\ and\ \bibinfo {author} {\bibfnamefont
  {P.}~\bibnamefont {Muggli}},\ }\bibfield  {title} {\bibinfo {title} {Seeding
  of self-modulation instability of a long electron bunch in a plasma},\ }\href
  {https://doi.org/10.1103/PhysRevLett.112.045001} {\bibfield  {journal}
  {\bibinfo  {journal} {Phys. Rev. Lett.}\ }\textbf {\bibinfo {volume} {112}},\
  \bibinfo {pages} {045001} (\bibinfo {year} {2014})}\BibitemShut {NoStop}%
\bibitem [{\citenamefont {Turner}\ \emph {et~al.}(2019)\citenamefont {Turner},
  \citenamefont {Adli}, \citenamefont {Ahuja}, \citenamefont {Apsimon},
  \citenamefont {Apsimon}, \citenamefont {Bachmann}, \citenamefont
  {Barros~Marin}, \citenamefont {Barrientos}, \citenamefont {Batsch},
  \citenamefont {Batkiewicz} \emph {et~al.}}]{PhysRevLett.122.054801}%
  \BibitemOpen
  \bibfield  {author} {\bibinfo {author} {\bibfnamefont {M.}~\bibnamefont
  {Turner}}, \bibinfo {author} {\bibfnamefont {E.}~\bibnamefont {Adli}},
  \bibinfo {author} {\bibfnamefont {A.}~\bibnamefont {Ahuja}}, \bibinfo
  {author} {\bibfnamefont {O.}~\bibnamefont {Apsimon}}, \bibinfo {author}
  {\bibfnamefont {R.}~\bibnamefont {Apsimon}}, \bibinfo {author} {\bibfnamefont
  {A.-M.}\ \bibnamefont {Bachmann}}, \bibinfo {author} {\bibfnamefont
  {M.}~\bibnamefont {Barros~Marin}}, \bibinfo {author} {\bibfnamefont
  {D.}~\bibnamefont {Barrientos}}, \bibinfo {author} {\bibfnamefont
  {F.}~\bibnamefont {Batsch}}, \bibinfo {author} {\bibfnamefont
  {J.}~\bibnamefont {Batkiewicz}}, \emph {et~al.} (\bibinfo {collaboration}
  {AWAKE Collaboration}),\ }\bibfield  {title} {\bibinfo {title} {Experimental
  observation of plasma wakefield growth driven by the seeded self-modulation
  of a proton bunch},\ }\href {https://doi.org/10.1103/PhysRevLett.122.054801}
  {\bibfield  {journal} {\bibinfo  {journal} {Phys. Rev. Lett.}\ }\textbf
  {\bibinfo {volume} {122}},\ \bibinfo {pages} {054801} (\bibinfo {year}
  {2019})}\BibitemShut {NoStop}%
\bibitem [{\citenamefont {Adli}\ \emph {et~al.}(2019)\citenamefont {Adli},
  \citenamefont {Ahuja}, \citenamefont {Apsimon}, \citenamefont {Apsimon},
  \citenamefont {Bachmann}, \citenamefont {Barrientos}, \citenamefont {Barros},
  \citenamefont {Batkiewicz}, \citenamefont {Batsch}, \citenamefont {Bauche}
  \emph {et~al.}}]{PhysRevLett.122.054802}%
  \BibitemOpen
  \bibfield  {author} {\bibinfo {author} {\bibfnamefont {E.}~\bibnamefont
  {Adli}}, \bibinfo {author} {\bibfnamefont {A.}~\bibnamefont {Ahuja}},
  \bibinfo {author} {\bibfnamefont {O.}~\bibnamefont {Apsimon}}, \bibinfo
  {author} {\bibfnamefont {R.}~\bibnamefont {Apsimon}}, \bibinfo {author}
  {\bibfnamefont {A.-M.}\ \bibnamefont {Bachmann}}, \bibinfo {author}
  {\bibfnamefont {D.}~\bibnamefont {Barrientos}}, \bibinfo {author}
  {\bibfnamefont {M.~M.}\ \bibnamefont {Barros}}, \bibinfo {author}
  {\bibfnamefont {J.}~\bibnamefont {Batkiewicz}}, \bibinfo {author}
  {\bibfnamefont {F.}~\bibnamefont {Batsch}}, \bibinfo {author} {\bibfnamefont
  {J.}~\bibnamefont {Bauche}}, \emph {et~al.} (\bibinfo {collaboration} {AWAKE
  Collaboration}),\ }\bibfield  {title} {\bibinfo {title} {Experimental
  observation of proton bunch modulation in a plasma at varying plasma
  densities},\ }\href {https://doi.org/10.1103/PhysRevLett.122.054802}
  {\bibfield  {journal} {\bibinfo  {journal} {Phys. Rev. Lett.}\ }\textbf
  {\bibinfo {volume} {122}},\ \bibinfo {pages} {054802} (\bibinfo {year}
  {2019})}\BibitemShut {NoStop}%
\bibitem [{\citenamefont {Lotov}\ \emph {et~al.}(2013)\citenamefont {Lotov},
  \citenamefont {Lotova}, \citenamefont {Lotov}, \citenamefont {Upadhyay},
  \citenamefont {T\"uckmantel}, \citenamefont {Pukhov},\ and\ \citenamefont
  {Caldwell}}]{Lotov2013PRAB}%
  \BibitemOpen
  \bibfield  {author} {\bibinfo {author} {\bibfnamefont {K.~V.}\ \bibnamefont
  {Lotov}}, \bibinfo {author} {\bibfnamefont {G.~Z.}\ \bibnamefont {Lotova}},
  \bibinfo {author} {\bibfnamefont {V.~I.}\ \bibnamefont {Lotov}}, \bibinfo
  {author} {\bibfnamefont {A.}~\bibnamefont {Upadhyay}}, \bibinfo {author}
  {\bibfnamefont {T.}~\bibnamefont {T\"uckmantel}}, \bibinfo {author}
  {\bibfnamefont {A.}~\bibnamefont {Pukhov}},\ and\ \bibinfo {author}
  {\bibfnamefont {A.}~\bibnamefont {Caldwell}},\ }\bibfield  {title} {\bibinfo
  {title} {Natural noise and external wakefield seeding in a proton-driven
  plasma accelerator},\ }\href {https://doi.org/10.1103/PhysRevSTAB.16.041301}
  {\bibfield  {journal} {\bibinfo  {journal} {Phys. Rev. ST Accel. Beams}\
  }\textbf {\bibinfo {volume} {16}},\ \bibinfo {pages} {041301} (\bibinfo
  {year} {2013})}\BibitemShut {NoStop}%
\bibitem [{\citenamefont {Schroeder}\ \emph {et~al.}(2013)\citenamefont
  {Schroeder}, \citenamefont {Benedetti}, \citenamefont {Esarey}, \citenamefont
  {Grüner},\ and\ \citenamefont {Leemans}}]{Schroeder2013PoP}%
  \BibitemOpen
  \bibfield  {author} {\bibinfo {author} {\bibfnamefont {C.~B.}\ \bibnamefont
  {Schroeder}}, \bibinfo {author} {\bibfnamefont {C.}~\bibnamefont
  {Benedetti}}, \bibinfo {author} {\bibfnamefont {E.}~\bibnamefont {Esarey}},
  \bibinfo {author} {\bibfnamefont {F.~J.}\ \bibnamefont {Grüner}},\ and\
  \bibinfo {author} {\bibfnamefont {W.~P.}\ \bibnamefont {Leemans}},\
  }\bibfield  {title} {\bibinfo {title} {Coherent seeding of self-modulated
  plasma wakefield accelerators},\ }\href {https://doi.org/10.1063/1.4803073}
  {\bibfield  {journal} {\bibinfo  {journal} {Physics of Plasmas}\ }\textbf
  {\bibinfo {volume} {20}},\ \bibinfo {pages} {056704} (\bibinfo {year}
  {2013})}\BibitemShut {NoStop}%
\bibitem [{\citenamefont {Siemon}\ \emph {et~al.}(2013)\citenamefont {Siemon},
  \citenamefont {Khudik}, \citenamefont {Austin~Yi}, \citenamefont {Pukhov},\
  and\ \citenamefont {Shvets}}]{Siemon2013PoP}%
  \BibitemOpen
  \bibfield  {author} {\bibinfo {author} {\bibfnamefont {C.}~\bibnamefont
  {Siemon}}, \bibinfo {author} {\bibfnamefont {V.}~\bibnamefont {Khudik}},
  \bibinfo {author} {\bibfnamefont {S.}~\bibnamefont {Austin~Yi}}, \bibinfo
  {author} {\bibfnamefont {A.}~\bibnamefont {Pukhov}},\ and\ \bibinfo {author}
  {\bibfnamefont {G.}~\bibnamefont {Shvets}},\ }\bibfield  {title} {\bibinfo
  {title} {Laser-seeded modulation instability in a proton driver plasma
  wakefield accelerator},\ }\href {https://doi.org/10.1063/1.4825245}
  {\bibfield  {journal} {\bibinfo  {journal} {Physics of Plasmas}\ }\textbf
  {\bibinfo {volume} {20}},\ \bibinfo {pages} {103111} (\bibinfo {year}
  {2013})}\BibitemShut {NoStop}%
\bibitem [{\citenamefont {Batsch}\ \emph {et~al.}(2021)\citenamefont {Batsch},
  \citenamefont {Muggli}, \citenamefont {Agnello}, \citenamefont {Ahdida},
  \citenamefont {Amoedo~Goncalves}, \citenamefont {Andrebe}, \citenamefont
  {Apsimon}, \citenamefont {Apsimon}, \citenamefont {Bachmann}, \citenamefont
  {Baistrukov} \emph {et~al.}}]{PhysRevLett.126.164802}%
  \BibitemOpen
  \bibfield  {author} {\bibinfo {author} {\bibfnamefont {F.}~\bibnamefont
  {Batsch}}, \bibinfo {author} {\bibfnamefont {P.}~\bibnamefont {Muggli}},
  \bibinfo {author} {\bibfnamefont {R.}~\bibnamefont {Agnello}}, \bibinfo
  {author} {\bibfnamefont {C.~C.}\ \bibnamefont {Ahdida}}, \bibinfo {author}
  {\bibfnamefont {M.~C.}\ \bibnamefont {Amoedo~Goncalves}}, \bibinfo {author}
  {\bibfnamefont {Y.}~\bibnamefont {Andrebe}}, \bibinfo {author} {\bibfnamefont
  {O.}~\bibnamefont {Apsimon}}, \bibinfo {author} {\bibfnamefont
  {R.}~\bibnamefont {Apsimon}}, \bibinfo {author} {\bibfnamefont {A.-M.}\
  \bibnamefont {Bachmann}}, \bibinfo {author} {\bibfnamefont {M.~A.}\
  \bibnamefont {Baistrukov}}, \emph {et~al.} (\bibinfo {collaboration} {AWAKE
  Collaboration}),\ }\bibfield  {title} {\bibinfo {title} {Transition between
  instability and seeded self-modulation of a relativistic particle bunch in
  plasma},\ }\href {https://doi.org/10.1103/PhysRevLett.126.164802} {\bibfield
  {journal} {\bibinfo  {journal} {Phys. Rev. Lett.}\ }\textbf {\bibinfo
  {volume} {126}},\ \bibinfo {pages} {164802} (\bibinfo {year}
  {2021})}\BibitemShut {NoStop}%
\bibitem [{\citenamefont {Muggli}\ and\ \citenamefont {for~the
  AWAKE~Collaboration}(2020)}]{Muggli_2020}%
  \BibitemOpen
  \bibfield  {author} {\bibinfo {author} {\bibfnamefont {P.}~\bibnamefont
  {Muggli}}\ and\ \bibinfo {author} {\bibnamefont {for~the
  AWAKE~Collaboration}},\ }\bibfield  {title} {\bibinfo {title} {Physics to
  plan \uppercase{AWAKE} \uppercase{R}un 2},\ }\href
  {https://doi.org/10.1088/1742-6596/1596/1/012008} {\bibfield  {journal}
  {\bibinfo  {journal} {Journal of Physics: Conference Series}\ }\textbf
  {\bibinfo {volume} {1596}},\ \bibinfo {pages} {012008} (\bibinfo {year}
  {2020})}\BibitemShut {NoStop}%
\bibitem [{\citenamefont {Verra}\ \emph {et~al.}(2021)\citenamefont {Verra},
  \citenamefont {Porta}, \citenamefont {Moon}, \citenamefont {Bachmann},
  \citenamefont {Gschwendtner},\ and\ \citenamefont
  {Muggli}}]{verra2021seeding}%
  \BibitemOpen
  \bibfield  {author} {\bibinfo {author} {\bibfnamefont {L.}~\bibnamefont
  {Verra}}, \bibinfo {author} {\bibfnamefont {G.~Z.~D.}\ \bibnamefont {Porta}},
  \bibinfo {author} {\bibfnamefont {K.~J.}\ \bibnamefont {Moon}}, \bibinfo
  {author} {\bibfnamefont {A.~M.}\ \bibnamefont {Bachmann}}, \bibinfo {author}
  {\bibfnamefont {E.}~\bibnamefont {Gschwendtner}},\ and\ \bibinfo {author}
  {\bibfnamefont {P.}~\bibnamefont {Muggli}},\ }\href
  {https://arxiv.org/abs/2106.12414} {\bibinfo {title} {Seeding of proton bunch
  self-modulation by an electron bunch in plasma}} (\bibinfo {year} {2021}),\
  \Eprint {https://arxiv.org/abs/2106.12414} {arXiv:2106.12414} \BibitemShut
  {NoStop}%
\bibitem [{\citenamefont {Verra}\ \emph {et~al.}(2022)\citenamefont {Verra},
  \citenamefont {Zevi Della~Porta}, \citenamefont {Pucek}, \citenamefont
  {Nechaeva}, \citenamefont {Wyler}, \citenamefont {Bergamaschi}, \citenamefont
  {Senes}, \citenamefont {Guran}, \citenamefont {Moody}, \citenamefont {Kedves}
  \emph {et~al.}}]{PhysRevLett.129.024802}%
  \BibitemOpen
  \bibfield  {author} {\bibinfo {author} {\bibfnamefont {L.}~\bibnamefont
  {Verra}}, \bibinfo {author} {\bibfnamefont {G.}~\bibnamefont {Zevi
  Della~Porta}}, \bibinfo {author} {\bibfnamefont {J.}~\bibnamefont {Pucek}},
  \bibinfo {author} {\bibfnamefont {T.}~\bibnamefont {Nechaeva}}, \bibinfo
  {author} {\bibfnamefont {S.}~\bibnamefont {Wyler}}, \bibinfo {author}
  {\bibfnamefont {M.}~\bibnamefont {Bergamaschi}}, \bibinfo {author}
  {\bibfnamefont {E.}~\bibnamefont {Senes}}, \bibinfo {author} {\bibfnamefont
  {E.}~\bibnamefont {Guran}}, \bibinfo {author} {\bibfnamefont {J.~T.}\
  \bibnamefont {Moody}}, \bibinfo {author} {\bibfnamefont {M.~A.}\ \bibnamefont
  {Kedves}}, \emph {et~al.} (\bibinfo {collaboration} {AWAKE Collaboration}),\
  }\bibfield  {title} {\bibinfo {title} {Controlled growth of the
  self-modulation of a relativistic proton bunch in plasma},\ }\href
  {https://doi.org/10.1103/PhysRevLett.129.024802} {\bibfield  {journal}
  {\bibinfo  {journal} {Phys. Rev. Lett.}\ }\textbf {\bibinfo {volume} {129}},\
  \bibinfo {pages} {024802} (\bibinfo {year} {2022})}\BibitemShut {NoStop}%
\bibitem [{\citenamefont {Schroeder}\ \emph {et~al.}(2012)\citenamefont
  {Schroeder}, \citenamefont {Benedetti}, \citenamefont {Esarey}, \citenamefont
  {Gr\"uner},\ and\ \citenamefont {Leemans}}]{PhysRevE.86.026402}%
  \BibitemOpen
  \bibfield  {author} {\bibinfo {author} {\bibfnamefont {C.~B.}\ \bibnamefont
  {Schroeder}}, \bibinfo {author} {\bibfnamefont {C.}~\bibnamefont
  {Benedetti}}, \bibinfo {author} {\bibfnamefont {E.}~\bibnamefont {Esarey}},
  \bibinfo {author} {\bibfnamefont {F.~J.}\ \bibnamefont {Gr\"uner}},\ and\
  \bibinfo {author} {\bibfnamefont {W.~P.}\ \bibnamefont {Leemans}},\
  }\bibfield  {title} {\bibinfo {title} {Coupled beam hose and self-modulation
  instabilities in overdense plasma},\ }\href
  {https://doi.org/10.1103/PhysRevE.86.026402} {\bibfield  {journal} {\bibinfo
  {journal} {Phys. Rev. E}\ }\textbf {\bibinfo {volume} {86}},\ \bibinfo
  {pages} {026402} (\bibinfo {year} {2012})}\BibitemShut {NoStop}%
\bibitem [{\citenamefont {Nechaeva}\ \emph {et~al.}(2024)\citenamefont
  {Nechaeva}, \citenamefont {Verra}, \citenamefont {Pucek}, \citenamefont
  {Ranc}, \citenamefont {Bergamaschi}, \citenamefont {Zevi Della~Porta},
  \citenamefont {Muggli}, \citenamefont {Agnello}, \citenamefont {Ahdida},
  \citenamefont {Amoedo} \emph {et~al.}}]{PhysRevLett.132.075001}%
  \BibitemOpen
  \bibfield  {author} {\bibinfo {author} {\bibfnamefont {T.}~\bibnamefont
  {Nechaeva}}, \bibinfo {author} {\bibfnamefont {L.}~\bibnamefont {Verra}},
  \bibinfo {author} {\bibfnamefont {J.}~\bibnamefont {Pucek}}, \bibinfo
  {author} {\bibfnamefont {L.}~\bibnamefont {Ranc}}, \bibinfo {author}
  {\bibfnamefont {M.}~\bibnamefont {Bergamaschi}}, \bibinfo {author}
  {\bibfnamefont {G.}~\bibnamefont {Zevi Della~Porta}}, \bibinfo {author}
  {\bibfnamefont {P.}~\bibnamefont {Muggli}}, \bibinfo {author} {\bibfnamefont
  {R.}~\bibnamefont {Agnello}}, \bibinfo {author} {\bibfnamefont {C.~C.}\
  \bibnamefont {Ahdida}}, \bibinfo {author} {\bibfnamefont {C.}~\bibnamefont
  {Amoedo}}, \emph {et~al.} (\bibinfo {collaboration} {AWAKE Collaboration}),\
  }\bibfield  {title} {\bibinfo {title} {Hosing of a long relativistic particle
  bunch in plasma},\ }\href {https://doi.org/10.1103/PhysRevLett.132.075001}
  {\bibfield  {journal} {\bibinfo  {journal} {Phys. Rev. Lett.}\ }\textbf
  {\bibinfo {volume} {132}},\ \bibinfo {pages} {075001} (\bibinfo {year}
  {2024})}\BibitemShut {NoStop}%
\bibitem [{\citenamefont {Yu}(1991)}]{yu1991generation}%
  \BibitemOpen
  \bibfield  {author} {\bibinfo {author} {\bibfnamefont {L.~H.}\ \bibnamefont
  {Yu}},\ }\bibfield  {title} {\bibinfo {title} {Generation of intense uv
  radiation by subharmonically seeded single-pass free-electron lasers},\
  }\href@noop {} {\bibfield  {journal} {\bibinfo  {journal} {Physical Review
  A}\ }\textbf {\bibinfo {volume} {44}},\ \bibinfo {pages} {5178} (\bibinfo
  {year} {1991})}\BibitemShut {NoStop}%
\bibitem [{\citenamefont {Yu}\ \emph {et~al.}(2000)\citenamefont {Yu},
  \citenamefont {Babzien}, \citenamefont {Ben-Zvi}, \citenamefont {DiMauro},
  \citenamefont {Doyuran}, \citenamefont {Graves}, \citenamefont {Johnson},
  \citenamefont {Krinsky}, \citenamefont {Malone}, \citenamefont {Pogorelsky}
  \emph {et~al.}}]{yu2000high}%
  \BibitemOpen
  \bibfield  {author} {\bibinfo {author} {\bibfnamefont {L.-H.}\ \bibnamefont
  {Yu}}, \bibinfo {author} {\bibfnamefont {M.}~\bibnamefont {Babzien}},
  \bibinfo {author} {\bibfnamefont {I.}~\bibnamefont {Ben-Zvi}}, \bibinfo
  {author} {\bibfnamefont {L.}~\bibnamefont {DiMauro}}, \bibinfo {author}
  {\bibfnamefont {A.}~\bibnamefont {Doyuran}}, \bibinfo {author} {\bibfnamefont
  {W.}~\bibnamefont {Graves}}, \bibinfo {author} {\bibfnamefont
  {E.}~\bibnamefont {Johnson}}, \bibinfo {author} {\bibfnamefont
  {S.}~\bibnamefont {Krinsky}}, \bibinfo {author} {\bibfnamefont
  {R.}~\bibnamefont {Malone}}, \bibinfo {author} {\bibfnamefont
  {I.}~\bibnamefont {Pogorelsky}}, \emph {et~al.},\ }\bibfield  {title}
  {\bibinfo {title} {{High-gain harmonic-generation free-electron laser}},\
  }\href@noop {} {\bibfield  {journal} {\bibinfo  {journal} {Science}\ }\textbf
  {\bibinfo {volume} {289}},\ \bibinfo {pages} {932} (\bibinfo {year}
  {2000})}\BibitemShut {NoStop}%
\bibitem [{\citenamefont {Allaria}\ \emph {et~al.}(2013)\citenamefont
  {Allaria}, \citenamefont {Castronovo}, \citenamefont {Cinquegrana},
  \citenamefont {Craievich}, \citenamefont {Dal~Forno}, \citenamefont
  {Danailov}, \citenamefont {D'Auria}, \citenamefont {Demidovich},
  \citenamefont {De~Ninno}, \citenamefont {Di~Mitri} \emph
  {et~al.}}]{allaria2013two}%
  \BibitemOpen
  \bibfield  {author} {\bibinfo {author} {\bibfnamefont {E.}~\bibnamefont
  {Allaria}}, \bibinfo {author} {\bibfnamefont {D.}~\bibnamefont {Castronovo}},
  \bibinfo {author} {\bibfnamefont {P.}~\bibnamefont {Cinquegrana}}, \bibinfo
  {author} {\bibfnamefont {P.}~\bibnamefont {Craievich}}, \bibinfo {author}
  {\bibfnamefont {M.}~\bibnamefont {Dal~Forno}}, \bibinfo {author}
  {\bibfnamefont {M.}~\bibnamefont {Danailov}}, \bibinfo {author}
  {\bibfnamefont {G.}~\bibnamefont {D'Auria}}, \bibinfo {author} {\bibfnamefont
  {A.}~\bibnamefont {Demidovich}}, \bibinfo {author} {\bibfnamefont
  {G.}~\bibnamefont {De~Ninno}}, \bibinfo {author} {\bibfnamefont
  {S.}~\bibnamefont {Di~Mitri}}, \emph {et~al.},\ }\bibfield  {title} {\bibinfo
  {title} {{Two-stage seeded soft-X-ray free-electron laser}},\ }\href@noop {}
  {\bibfield  {journal} {\bibinfo  {journal} {Nature Photonics}\ }\textbf
  {\bibinfo {volume} {7}},\ \bibinfo {pages} {913} (\bibinfo {year}
  {2013})}\BibitemShut {NoStop}%
\bibitem [{\citenamefont {Muggli}\ \emph {et~al.}(2017)\citenamefont {Muggli},
  \citenamefont {Adli}, \citenamefont {Apsimon} \emph
  {et~al.}}]{Muggli_2018_PPCF}%
  \BibitemOpen
  \bibfield  {author} {\bibinfo {author} {\bibfnamefont {P.}~\bibnamefont
  {Muggli}}, \bibinfo {author} {\bibfnamefont {E.}~\bibnamefont {Adli}},
  \bibinfo {author} {\bibfnamefont {R.}~\bibnamefont {Apsimon}}, \emph {et~al.}
  (\bibinfo {collaboration} {AWAKE Collaboration}),\ }\bibfield  {title}
  {\bibinfo {title} {Awake readiness for the study of the seeded
  self-modulation of a 400 gev proton bunch},\ }\href
  {https://doi.org/10.1088/1361-6587/aa941c} {\bibfield  {journal} {\bibinfo
  {journal} {Plasma Physics and Controlled Fusion}\ }\textbf {\bibinfo {volume}
  {60}},\ \bibinfo {pages} {014046} (\bibinfo {year} {2017})}\BibitemShut
  {NoStop}%
\bibitem [{\citenamefont {Stupakov}(2009)}]{EEHG_PhysRevLett.102.074801}%
  \BibitemOpen
  \bibfield  {author} {\bibinfo {author} {\bibfnamefont {G.}~\bibnamefont
  {Stupakov}},\ }\bibfield  {title} {\bibinfo {title} {Using the beam-echo
  effect for generation of short-wavelength radiation},\ }\href
  {https://doi.org/10.1103/PhysRevLett.102.074801} {\bibfield  {journal}
  {\bibinfo  {journal} {Phys. Rev. Lett.}\ }\textbf {\bibinfo {volume} {102}},\
  \bibinfo {pages} {074801} (\bibinfo {year} {2009})}\BibitemShut {NoStop}%
\bibitem [{\citenamefont {Dolgashev}\ \emph {et~al.}(2021)\citenamefont
  {Dolgashev}, \citenamefont {Faillace}, \citenamefont {Spataro}, \citenamefont
  {Tantawi},\ and\ \citenamefont
  {Bonifazi}}]{RF_cavity_PhysRevAccelBeams.24.081002}%
  \BibitemOpen
  \bibfield  {author} {\bibinfo {author} {\bibfnamefont {V.~A.}\ \bibnamefont
  {Dolgashev}}, \bibinfo {author} {\bibfnamefont {L.}~\bibnamefont {Faillace}},
  \bibinfo {author} {\bibfnamefont {B.}~\bibnamefont {Spataro}}, \bibinfo
  {author} {\bibfnamefont {S.}~\bibnamefont {Tantawi}},\ and\ \bibinfo {author}
  {\bibfnamefont {R.}~\bibnamefont {Bonifazi}},\ }\bibfield  {title} {\bibinfo
  {title} {High-gradient rf tests of welded $x$-band accelerating cavities},\
  }\href {https://doi.org/10.1103/PhysRevAccelBeams.24.081002} {\bibfield
  {journal} {\bibinfo  {journal} {Phys. Rev. Accel. Beams}\ }\textbf {\bibinfo
  {volume} {24}},\ \bibinfo {pages} {081002} (\bibinfo {year}
  {2021})}\BibitemShut {NoStop}%
\bibitem [{\citenamefont {D'Auria}\ \emph {et~al.}(2021)\citenamefont
  {D'Auria}, \citenamefont {Thompson}, \citenamefont {Clarke}, \citenamefont
  {Ferrario}, \citenamefont {Wuensch}, \citenamefont {Nguyen}, \citenamefont
  {Aksoy}, \citenamefont {Rochow}, \citenamefont {Chianchi}, \citenamefont
  {Latina},\ and\ \citenamefont {Aicheler}}]{XLS_design_d_auria_2021_6375645}%
  \BibitemOpen
  \bibfield  {author} {\bibinfo {author} {\bibfnamefont {G.}~\bibnamefont
  {D'Auria}}, \bibinfo {author} {\bibfnamefont {N.}~\bibnamefont {Thompson}},
  \bibinfo {author} {\bibfnamefont {J.}~\bibnamefont {Clarke}}, \bibinfo
  {author} {\bibfnamefont {M.}~\bibnamefont {Ferrario}}, \bibinfo {author}
  {\bibfnamefont {W.}~\bibnamefont {Wuensch}}, \bibinfo {author} {\bibfnamefont
  {F.}~\bibnamefont {Nguyen}}, \bibinfo {author} {\bibfnamefont
  {A.}~\bibnamefont {Aksoy}}, \bibinfo {author} {\bibfnamefont
  {R.}~\bibnamefont {Rochow}}, \bibinfo {author} {\bibfnamefont
  {A.}~\bibnamefont {Chianchi}}, \bibinfo {author} {\bibfnamefont
  {A.}~\bibnamefont {Latina}},\ and\ \bibinfo {author} {\bibfnamefont
  {M.}~\bibnamefont {Aicheler}},\ }\href
  {https://doi.org/10.5281/zenodo.6375645} {\bibinfo {title} {Xls - d2.3:
  Conceptual design report}} (\bibinfo {year} {2021})\BibitemShut {NoStop}%
\bibitem [{\citenamefont {Rossi}(2003)}]{LHC_main_dipole}%
  \BibitemOpen
  \bibfield  {author} {\bibinfo {author} {\bibfnamefont {L.}~\bibnamefont
  {Rossi}},\ }\bibfield  {title} {\bibinfo {title} {The lhc superconducting
  magnets},\ }in\ \href {https://doi.org/10.1109/PAC.2003.1288863} {\emph
  {\bibinfo {booktitle} {Proceedings of the 2003 Particle Accelerator
  Conference}}},\ Vol.~\bibinfo {volume} {1}\ (\bibinfo {year} {2003})\ pp.\
  \bibinfo {pages} {141--145 Vol.1}\BibitemShut {NoStop}%
\bibitem [{\citenamefont {Wang}\ \emph {et~al.}(2024)\citenamefont {Wang},
  \citenamefont {Feng}, \citenamefont {Wang}, \citenamefont {Shi},
  \citenamefont {Li}, \citenamefont {Ma}, \citenamefont {Wang}, \citenamefont
  {Zhang}, \citenamefont {Liao}, \citenamefont {Li}, \citenamefont {Wang},
  \citenamefont {Kang}, \citenamefont {Yang}, \citenamefont {Zhou},
  \citenamefont {Chen}, \citenamefont {Zhao},\ and\ \citenamefont
  {Xu}}]{IHEP_13T_magnet}%
  \BibitemOpen
  \bibfield  {author} {\bibinfo {author} {\bibfnamefont {C.}~\bibnamefont
  {Wang}}, \bibinfo {author} {\bibfnamefont {Z.}~\bibnamefont {Feng}}, \bibinfo
  {author} {\bibfnamefont {Y.}~\bibnamefont {Wang}}, \bibinfo {author}
  {\bibfnamefont {J.}~\bibnamefont {Shi}}, \bibinfo {author} {\bibfnamefont
  {W.}~\bibnamefont {Li}}, \bibinfo {author} {\bibfnamefont {R.}~\bibnamefont
  {Ma}}, \bibinfo {author} {\bibfnamefont {Y.}~\bibnamefont {Wang}}, \bibinfo
  {author} {\bibfnamefont {H.}~\bibnamefont {Zhang}}, \bibinfo {author}
  {\bibfnamefont {K.}~\bibnamefont {Liao}}, \bibinfo {author} {\bibfnamefont
  {C.}~\bibnamefont {Li}}, \bibinfo {author} {\bibfnamefont {J.}~\bibnamefont
  {Wang}}, \bibinfo {author} {\bibfnamefont {R.}~\bibnamefont {Kang}}, \bibinfo
  {author} {\bibfnamefont {H.}~\bibnamefont {Yang}}, \bibinfo {author}
  {\bibfnamefont {J.}~\bibnamefont {Zhou}}, \bibinfo {author} {\bibfnamefont
  {X.}~\bibnamefont {Chen}}, \bibinfo {author} {\bibfnamefont {L.}~\bibnamefont
  {Zhao}},\ and\ \bibinfo {author} {\bibfnamefont {Q.}~\bibnamefont {Xu}},\
  }\bibfield  {title} {\bibinfo {title} {Design and fabrication of a 13-t
  twin-aperture superconducting dipole magnet with graded common-coil
  configuration},\ }\href {https://doi.org/10.1109/TASC.2023.3346368}
  {\bibfield  {journal} {\bibinfo  {journal} {IEEE Transactions on Applied
  Superconductivity}\ }\textbf {\bibinfo {volume} {34}},\ \bibinfo {pages} {1}
  (\bibinfo {year} {2024})}\BibitemShut {NoStop}%
\bibitem [{\citenamefont {Zlobin}\ \emph {et~al.}(2020)\citenamefont {Zlobin},
  \citenamefont {Novitski}, \citenamefont {Barzi}, \citenamefont {Kashikhin},
  \citenamefont {Carmichael}, \citenamefont {Caspi}, \citenamefont
  {Chlachidze}, \citenamefont {Krave}, \citenamefont {Orozco}, \citenamefont
  {Schoerling}, \citenamefont {Stoynev}, \citenamefont {Tommasini},\ and\
  \citenamefont {Turrioni}}]{Fermilab_15T_magnet}%
  \BibitemOpen
  \bibfield  {author} {\bibinfo {author} {\bibfnamefont {A.~V.}\ \bibnamefont
  {Zlobin}}, \bibinfo {author} {\bibfnamefont {I.}~\bibnamefont {Novitski}},
  \bibinfo {author} {\bibfnamefont {E.}~\bibnamefont {Barzi}}, \bibinfo
  {author} {\bibfnamefont {V.~V.}\ \bibnamefont {Kashikhin}}, \bibinfo {author}
  {\bibfnamefont {J.}~\bibnamefont {Carmichael}}, \bibinfo {author}
  {\bibfnamefont {S.}~\bibnamefont {Caspi}}, \bibinfo {author} {\bibfnamefont
  {G.}~\bibnamefont {Chlachidze}}, \bibinfo {author} {\bibfnamefont
  {S.}~\bibnamefont {Krave}}, \bibinfo {author} {\bibfnamefont
  {C.}~\bibnamefont {Orozco}}, \bibinfo {author} {\bibfnamefont
  {D.}~\bibnamefont {Schoerling}}, \bibinfo {author} {\bibfnamefont
  {S.}~\bibnamefont {Stoynev}}, \bibinfo {author} {\bibfnamefont
  {D.}~\bibnamefont {Tommasini}},\ and\ \bibinfo {author} {\bibfnamefont
  {D.}~\bibnamefont {Turrioni}},\ }\bibfield  {title} {\bibinfo {title}
  {Development and first test of the 15 t nb3sn dipole demonstrator mdpct1},\
  }\href {https://doi.org/10.1109/TASC.2020.2967686} {\bibfield  {journal}
  {\bibinfo  {journal} {IEEE Transactions on Applied Superconductivity}\
  }\textbf {\bibinfo {volume} {30}},\ \bibinfo {pages} {1} (\bibinfo {year}
  {2020})}\BibitemShut {NoStop}%
\bibitem [{\citenamefont {Perez}\ \emph {et~al.}(2016)\citenamefont {Perez},
  \citenamefont {Bajas}, \citenamefont {Bajko}, \citenamefont {Bottura},
  \citenamefont {Bordini}, \citenamefont {Chiuchiolo}, \citenamefont {De~Rijk},
  \citenamefont {Ferracin}, \citenamefont {Feuvrier}, \citenamefont
  {Grosclaude}, \citenamefont {Juchno}, \citenamefont {Rochepault},
  \citenamefont {Rysti},\ and\ \citenamefont {Sarasola}}]{CERN_16T_magnet}%
  \BibitemOpen
  \bibfield  {author} {\bibinfo {author} {\bibfnamefont {J.~C.}\ \bibnamefont
  {Perez}}, \bibinfo {author} {\bibfnamefont {H.}~\bibnamefont {Bajas}},
  \bibinfo {author} {\bibfnamefont {M.}~\bibnamefont {Bajko}}, \bibinfo
  {author} {\bibfnamefont {L.}~\bibnamefont {Bottura}}, \bibinfo {author}
  {\bibfnamefont {B.}~\bibnamefont {Bordini}}, \bibinfo {author} {\bibfnamefont
  {A.}~\bibnamefont {Chiuchiolo}}, \bibinfo {author} {\bibfnamefont
  {G.}~\bibnamefont {De~Rijk}}, \bibinfo {author} {\bibfnamefont
  {P.}~\bibnamefont {Ferracin}}, \bibinfo {author} {\bibfnamefont
  {J.}~\bibnamefont {Feuvrier}}, \bibinfo {author} {\bibfnamefont
  {P.}~\bibnamefont {Grosclaude}}, \bibinfo {author} {\bibfnamefont
  {M.}~\bibnamefont {Juchno}}, \bibinfo {author} {\bibfnamefont
  {E.}~\bibnamefont {Rochepault}}, \bibinfo {author} {\bibfnamefont
  {J.}~\bibnamefont {Rysti}},\ and\ \bibinfo {author} {\bibfnamefont
  {X.}~\bibnamefont {Sarasola}},\ }\bibfield  {title} {\bibinfo {title} {16 t
  nb3sn racetrack model coil test result},\ }\href
  {https://doi.org/10.1109/TASC.2016.2530684} {\bibfield  {journal} {\bibinfo
  {journal} {IEEE Transactions on Applied Superconductivity}\ }\textbf
  {\bibinfo {volume} {26}},\ \bibinfo {pages} {1} (\bibinfo {year}
  {2016})}\BibitemShut {NoStop}%
\bibitem [{\citenamefont {Jing}\ \emph {et~al.}(2022)\citenamefont {Jing},
  \citenamefont {Power}, \citenamefont {Shao}, \citenamefont {Ha},
  \citenamefont {Piot}, \citenamefont {Lu}, \citenamefont {Zholents},
  \citenamefont {Kanareykin}, \citenamefont {Kuzikov}, \citenamefont
  {Rosenzweig} \emph {et~al.}}]{jing2022continuous}%
  \BibitemOpen
  \bibfield  {author} {\bibinfo {author} {\bibfnamefont {C.}~\bibnamefont
  {Jing}}, \bibinfo {author} {\bibfnamefont {J.}~\bibnamefont {Power}},
  \bibinfo {author} {\bibfnamefont {J.}~\bibnamefont {Shao}}, \bibinfo {author}
  {\bibfnamefont {G.}~\bibnamefont {Ha}}, \bibinfo {author} {\bibfnamefont
  {P.}~\bibnamefont {Piot}}, \bibinfo {author} {\bibfnamefont {X.}~\bibnamefont
  {Lu}}, \bibinfo {author} {\bibfnamefont {A.}~\bibnamefont {Zholents}},
  \bibinfo {author} {\bibfnamefont {A.}~\bibnamefont {Kanareykin}}, \bibinfo
  {author} {\bibfnamefont {S.}~\bibnamefont {Kuzikov}}, \bibinfo {author}
  {\bibfnamefont {J.~B.}\ \bibnamefont {Rosenzweig}}, \emph {et~al.},\
  }\bibfield  {title} {\bibinfo {title} {Continuous and coordinated efforts of
  structure wakefield acceleration (swfa) development for an energy frontier
  machine},\ }\href@noop {} {\bibfield  {journal} {\bibinfo  {journal} {arXiv
  preprint arXiv:2203.08275}\ } (\bibinfo {year} {2022})}\BibitemShut {NoStop}%
\bibitem [{\citenamefont {Lotov}(2003)}]{PhysRevSTAB.6.061301}%
  \BibitemOpen
  \bibfield  {author} {\bibinfo {author} {\bibfnamefont {K.~V.}\ \bibnamefont
  {Lotov}},\ }\bibfield  {title} {\bibinfo {title} {Fine wakefield structure in
  the blowout regime of plasma wakefield accelerators},\ }\href
  {https://doi.org/10.1103/PhysRevSTAB.6.061301} {\bibfield  {journal}
  {\bibinfo  {journal} {Phys. Rev. ST Accel. Beams}\ }\textbf {\bibinfo
  {volume} {6}},\ \bibinfo {pages} {061301} (\bibinfo {year}
  {2003})}\BibitemShut {NoStop}%
\bibitem [{\citenamefont {Sosedkin}\ and\ \citenamefont
  {Lotov}(2016)}]{SOSEDKIN2016350}%
  \BibitemOpen
  \bibfield  {author} {\bibinfo {author} {\bibfnamefont {A.}~\bibnamefont
  {Sosedkin}}\ and\ \bibinfo {author} {\bibfnamefont {K.}~\bibnamefont
  {Lotov}},\ }\bibfield  {title} {\bibinfo {title} {Lcode: A parallel
  quasistatic code for computationally heavy problems of plasma wakefield
  acceleration},\ }\href
  {https://doi.org/https://doi.org/10.1016/j.nima.2015.12.032} {\bibfield
  {journal} {\bibinfo  {journal} {Nuclear Instruments and Methods in Physics
  Research Section A: Accelerators, Spectrometers, Detectors and Associated
  Equipment}\ }\textbf {\bibinfo {volume} {829}},\ \bibinfo {pages} {350}
  (\bibinfo {year} {2016})}\BibitemShut {NoStop}%
\bibitem [{sup()}]{supplement}%
  \BibitemOpen
  \bibinfo {note} {See Supplemental Material for more details.}\BibitemShut
  {Stop}%
\bibitem [{\citenamefont {Esarey}\ \emph {et~al.}(2009)\citenamefont {Esarey},
  \citenamefont {Schroeder},\ and\ \citenamefont
  {Leemans}}]{RevModPhys.81.1229}%
  \BibitemOpen
  \bibfield  {author} {\bibinfo {author} {\bibfnamefont {E.}~\bibnamefont
  {Esarey}}, \bibinfo {author} {\bibfnamefont {C.~B.}\ \bibnamefont
  {Schroeder}},\ and\ \bibinfo {author} {\bibfnamefont {W.~P.}\ \bibnamefont
  {Leemans}},\ }\bibfield  {title} {\bibinfo {title} {Physics of laser-driven
  plasma-based electron accelerators},\ }\href
  {https://doi.org/10.1103/RevModPhys.81.1229} {\bibfield  {journal} {\bibinfo
  {journal} {Rev. Mod. Phys.}\ }\textbf {\bibinfo {volume} {81}},\ \bibinfo
  {pages} {1229} (\bibinfo {year} {2009})}\BibitemShut {NoStop}%
\bibitem [{\citenamefont {Muggli}\ \emph {et~al.}(2008)\citenamefont {Muggli},
  \citenamefont {Yakimenko}, \citenamefont {Babzien}, \citenamefont {Kallos},\
  and\ \citenamefont {Kusche}}]{PhysRevLett.101.054801}%
  \BibitemOpen
  \bibfield  {author} {\bibinfo {author} {\bibfnamefont {P.}~\bibnamefont
  {Muggli}}, \bibinfo {author} {\bibfnamefont {V.}~\bibnamefont {Yakimenko}},
  \bibinfo {author} {\bibfnamefont {M.}~\bibnamefont {Babzien}}, \bibinfo
  {author} {\bibfnamefont {E.}~\bibnamefont {Kallos}},\ and\ \bibinfo {author}
  {\bibfnamefont {K.~P.}\ \bibnamefont {Kusche}},\ }\bibfield  {title}
  {\bibinfo {title} {{Generation of Trains of Electron Microbunches with
  Adjustable Subpicosecond Spacing}},\ }\href
  {https://doi.org/10.1103/PhysRevLett.101.054801} {\bibfield  {journal}
  {\bibinfo  {journal} {Phys. Rev. Lett.}\ }\textbf {\bibinfo {volume} {101}},\
  \bibinfo {pages} {054801} (\bibinfo {year} {2008})}\BibitemShut {NoStop}%
\bibitem [{\citenamefont {Umstadter}\ \emph {et~al.}(1994)\citenamefont
  {Umstadter}, \citenamefont {Esarey},\ and\ \citenamefont
  {Kim}}]{UmstadterPhysRevLett.72.1224}%
  \BibitemOpen
  \bibfield  {author} {\bibinfo {author} {\bibfnamefont {D.}~\bibnamefont
  {Umstadter}}, \bibinfo {author} {\bibfnamefont {E.}~\bibnamefont {Esarey}},\
  and\ \bibinfo {author} {\bibfnamefont {J.}~\bibnamefont {Kim}},\ }\bibfield
  {title} {\bibinfo {title} {Nonlinear plasma waves resonantly driven by
  optimized laser pulse trains},\ }\href
  {https://doi.org/10.1103/PhysRevLett.72.1224} {\bibfield  {journal} {\bibinfo
   {journal} {Phys. Rev. Lett.}\ }\textbf {\bibinfo {volume} {72}},\ \bibinfo
  {pages} {1224} (\bibinfo {year} {1994})}\BibitemShut {NoStop}%
\bibitem [{\citenamefont {Verra}\ \emph {et~al.}(2025)\citenamefont {Verra},
  \citenamefont {Galletti}, \citenamefont {Anania}, \citenamefont {Biagioni},
  \citenamefont {Carillo}, \citenamefont {Chiadroni}, \citenamefont {Cianchi},
  \citenamefont {Costa}, \citenamefont {Crincoli}, \citenamefont {Del~Dotto}
  \emph {et~al.}}]{Verra25PRE}%
  \BibitemOpen
  \bibfield  {author} {\bibinfo {author} {\bibfnamefont {L.}~\bibnamefont
  {Verra}}, \bibinfo {author} {\bibfnamefont {M.}~\bibnamefont {Galletti}},
  \bibinfo {author} {\bibfnamefont {M.~P.}\ \bibnamefont {Anania}}, \bibinfo
  {author} {\bibfnamefont {A.}~\bibnamefont {Biagioni}}, \bibinfo {author}
  {\bibfnamefont {M.}~\bibnamefont {Carillo}}, \bibinfo {author} {\bibfnamefont
  {E.}~\bibnamefont {Chiadroni}}, \bibinfo {author} {\bibfnamefont
  {A.}~\bibnamefont {Cianchi}}, \bibinfo {author} {\bibfnamefont
  {G.}~\bibnamefont {Costa}}, \bibinfo {author} {\bibfnamefont
  {L.}~\bibnamefont {Crincoli}}, \bibinfo {author} {\bibfnamefont
  {A.}~\bibnamefont {Del~Dotto}}, \emph {et~al.},\ }\bibfield  {title}
  {\bibinfo {title} {Resonant excitation of plasma wakefields with a train of
  relativistic particle bunches},\ }\href {https://doi.org/10.1103/x4xl-4fnp}
  {\bibfield  {journal} {\bibinfo  {journal} {Phys. Rev. E}\ }\textbf {\bibinfo
  {volume} {112}},\ \bibinfo {pages} {045205} (\bibinfo {year}
  {2025})}\BibitemShut {NoStop}%
\bibitem [{\citenamefont {Baistrukov}\ and\ \citenamefont
  {Lotov}(2022)}]{Baistrukov_2022_PPCF}%
  \BibitemOpen
  \bibfield  {author} {\bibinfo {author} {\bibfnamefont {M.~A.}\ \bibnamefont
  {Baistrukov}}\ and\ \bibinfo {author} {\bibfnamefont {K.~V.}\ \bibnamefont
  {Lotov}},\ }\bibfield  {title} {\bibinfo {title} {Evolution of equilibrium
  particle beams in plasma under external wakefields},\ }\href
  {https://doi.org/10.1088/1361-6587/ac6ffe} {\bibfield  {journal} {\bibinfo
  {journal} {Plasma Physics and Controlled Fusion}\ }\textbf {\bibinfo {volume}
  {64}},\ \bibinfo {pages} {075003} (\bibinfo {year} {2022})}\BibitemShut
  {NoStop}%
\bibitem [{\citenamefont {Verra}\ \emph {et~al.}(2024)\citenamefont {Verra},
  \citenamefont {Amoedo}, \citenamefont {Torrado}, \citenamefont {Clairembaud},
  \citenamefont {Mezger}, \citenamefont {Pannell}, \citenamefont {Pucek},
  \citenamefont {van Gils}, \citenamefont {Bergamaschi}, \citenamefont {Zevi
  Della~Porta} \emph {et~al.}}]{PhysRevE.109.055203}%
  \BibitemOpen
  \bibfield  {author} {\bibinfo {author} {\bibfnamefont {L.}~\bibnamefont
  {Verra}}, \bibinfo {author} {\bibfnamefont {C.}~\bibnamefont {Amoedo}},
  \bibinfo {author} {\bibfnamefont {N.}~\bibnamefont {Torrado}}, \bibinfo
  {author} {\bibfnamefont {A.}~\bibnamefont {Clairembaud}}, \bibinfo {author}
  {\bibfnamefont {J.}~\bibnamefont {Mezger}}, \bibinfo {author} {\bibfnamefont
  {F.}~\bibnamefont {Pannell}}, \bibinfo {author} {\bibfnamefont
  {J.}~\bibnamefont {Pucek}}, \bibinfo {author} {\bibfnamefont
  {N.}~\bibnamefont {van Gils}}, \bibinfo {author} {\bibfnamefont
  {M.}~\bibnamefont {Bergamaschi}}, \bibinfo {author} {\bibfnamefont
  {G.}~\bibnamefont {Zevi Della~Porta}}, \emph {et~al.} (\bibinfo
  {collaboration} {AWAKE Collaboration}),\ }\bibfield  {title} {\bibinfo
  {title} {Filamentation of a relativistic proton bunch in plasma},\ }\href
  {https://doi.org/10.1103/PhysRevE.109.055203} {\bibfield  {journal} {\bibinfo
   {journal} {Phys. Rev. E}\ }\textbf {\bibinfo {volume} {109}},\ \bibinfo
  {pages} {055203} (\bibinfo {year} {2024})}\BibitemShut {NoStop}%
\bibitem [{\citenamefont {Gschwendtner}\ \emph {et~al.}(2022)\citenamefont
  {Gschwendtner}, \citenamefont {Lotov},\ and\ \citenamefont
  {Muggli}}]{gschwendtner2022awakerun2programme}%
  \BibitemOpen
  \bibfield  {author} {\bibinfo {author} {\bibfnamefont {E.}~\bibnamefont
  {Gschwendtner}}, \bibinfo {author} {\bibfnamefont {K.}~\bibnamefont
  {Lotov}},\ and\ \bibinfo {author} {\bibfnamefont {P.}~\bibnamefont
  {Muggli}},\ }\href {https://arxiv.org/abs/2206.06040} {\bibinfo {title} {The
  awake run 2 programme and beyond}} (\bibinfo {year} {2022}),\ \Eprint
  {https://arxiv.org/abs/2206.06040} {arXiv:2206.06040 [physics.acc-ph]}
  \BibitemShut {NoStop}%
\bibitem [{\citenamefont {Vieira}\ \emph {et~al.}(2014)\citenamefont {Vieira},
  \citenamefont {Mori},\ and\ \citenamefont {Muggli}}]{PhysRevLett.112.205001}%
  \BibitemOpen
  \bibfield  {author} {\bibinfo {author} {\bibfnamefont {J.}~\bibnamefont
  {Vieira}}, \bibinfo {author} {\bibfnamefont {W.~B.}\ \bibnamefont {Mori}},\
  and\ \bibinfo {author} {\bibfnamefont {P.}~\bibnamefont {Muggli}},\
  }\bibfield  {title} {\bibinfo {title} {Hosing instability suppression in
  self-modulated plasma wakefields},\ }\href
  {https://doi.org/10.1103/PhysRevLett.112.205001} {\bibfield  {journal}
  {\bibinfo  {journal} {Phys. Rev. Lett.}\ }\textbf {\bibinfo {volume} {112}},\
  \bibinfo {pages} {205001} (\bibinfo {year} {2014})}\BibitemShut {NoStop}%
\bibitem [{\citenamefont {Huang}\ \emph {et~al.}(2006)\citenamefont {Huang},
  \citenamefont {Decyk}, \citenamefont {Ren}, \citenamefont {Zhou},
  \citenamefont {Lu}, \citenamefont {Mori}, \citenamefont {Cooley},
  \citenamefont {Antonsen},\ and\ \citenamefont {Katsouleas}}]{QuickPIC2006}%
  \BibitemOpen
  \bibfield  {author} {\bibinfo {author} {\bibfnamefont {C.}~\bibnamefont
  {Huang}}, \bibinfo {author} {\bibfnamefont {V.~K.}\ \bibnamefont {Decyk}},
  \bibinfo {author} {\bibfnamefont {C.}~\bibnamefont {Ren}}, \bibinfo {author}
  {\bibfnamefont {M.}~\bibnamefont {Zhou}}, \bibinfo {author} {\bibfnamefont
  {W.}~\bibnamefont {Lu}}, \bibinfo {author} {\bibfnamefont {W.~B.}\
  \bibnamefont {Mori}}, \bibinfo {author} {\bibfnamefont {J.~H.}\ \bibnamefont
  {Cooley}}, \bibinfo {author} {\bibfnamefont {T.~M.}\ \bibnamefont
  {Antonsen}},\ and\ \bibinfo {author} {\bibfnamefont {T.}~\bibnamefont
  {Katsouleas}},\ }\bibfield  {title} {\bibinfo {title} {Quickpic: A highly
  efficient particle-in-cell code for modeling wakefield acceleration in
  plasmas},\ }\href {https://doi.org/https://doi.org/10.1016/j.jcp.2006.01.039}
  {\bibfield  {journal} {\bibinfo  {journal} {Journal of Computational
  Physics}\ }\textbf {\bibinfo {volume} {217}},\ \bibinfo {pages} {658}
  (\bibinfo {year} {2006})}\BibitemShut {NoStop}%
\bibitem [{\citenamefont {An}\ \emph {et~al.}(2013)\citenamefont {An},
  \citenamefont {Decyk}, \citenamefont {Mori},\ and\ \citenamefont
  {Antonsen}}]{An2013QuickPIC}%
  \BibitemOpen
  \bibfield  {author} {\bibinfo {author} {\bibfnamefont {W.}~\bibnamefont
  {An}}, \bibinfo {author} {\bibfnamefont {V.~K.}\ \bibnamefont {Decyk}},
  \bibinfo {author} {\bibfnamefont {W.~B.}\ \bibnamefont {Mori}},\ and\
  \bibinfo {author} {\bibfnamefont {T.~M.}\ \bibnamefont {Antonsen}},\
  }\bibfield  {title} {\bibinfo {title} {An improved iteration loop for the
  three dimensional quasi-static particle-in-cell algorithm: Quickpic},\ }\href
  {https://doi.org/https://doi.org/10.1016/j.jcp.2013.05.020} {\bibfield
  {journal} {\bibinfo  {journal} {Journal of Computational Physics}\ }\textbf
  {\bibinfo {volume} {250}},\ \bibinfo {pages} {165} (\bibinfo {year}
  {2013})}\BibitemShut {NoStop}%
\bibitem [{\citenamefont {Li}\ \emph {et~al.}(2026{\natexlab{a}})\citenamefont
  {Li}, \citenamefont {Xia}, \citenamefont {Yang}, \citenamefont {Liu},
  \citenamefont {Zhu},\ and\ \citenamefont
  {Li}}]{li2025numericalinvestigationsheavyion}%
  \BibitemOpen
  \bibfield  {author} {\bibinfo {author} {\bibfnamefont {J.}~\bibnamefont
  {Li}}, \bibinfo {author} {\bibfnamefont {G.}~\bibnamefont {Xia}}, \bibinfo
  {author} {\bibfnamefont {J.}~\bibnamefont {Yang}}, \bibinfo {author}
  {\bibfnamefont {J.}~\bibnamefont {Liu}}, \bibinfo {author} {\bibfnamefont
  {R.}~\bibnamefont {Zhu}},\ and\ \bibinfo {author} {\bibfnamefont
  {G.}~\bibnamefont {Li}},\ }\bibfield  {title} {\bibinfo {title} {Numerical
  investigations of heavy ion-driven plasma wakefield acceleration},\ }\href
  {https://doi.org/10.1063/5.0316747} {\bibfield  {journal} {\bibinfo
  {journal} {Physics of Plasmas}\ }\textbf {\bibinfo {volume} {33}},\ \bibinfo
  {pages} {033102} (\bibinfo {year} {2026}{\natexlab{a}})}\BibitemShut
  {NoStop}%
\bibitem [{\citenamefont {Li}\ \emph {et~al.}(2026{\natexlab{b}})\citenamefont
  {Li}, \citenamefont {Xia}, \citenamefont {Yang}, \citenamefont {Liu},
  \citenamefont {Zhang}, \citenamefont {Zhang},\ and\ \citenamefont
  {Qiao}}]{li2025numericalsimulationselectronacceleration}%
  \BibitemOpen
  \bibfield  {author} {\bibinfo {author} {\bibfnamefont {J.}~\bibnamefont
  {Li}}, \bibinfo {author} {\bibfnamefont {G.}~\bibnamefont {Xia}}, \bibinfo
  {author} {\bibfnamefont {J.}~\bibnamefont {Yang}}, \bibinfo {author}
  {\bibfnamefont {J.}~\bibnamefont {Liu}}, \bibinfo {author} {\bibfnamefont
  {Q.}~\bibnamefont {Zhang}}, \bibinfo {author} {\bibfnamefont
  {Z.}~\bibnamefont {Zhang}},\ and\ \bibinfo {author} {\bibfnamefont
  {X.}~\bibnamefont {Qiao}},\ }\bibfield  {title} {\bibinfo {title} {Numerical
  simulations of electron acceleration driven by heavy ion beams in plasma with
  alternating density gradients},\ }\href
  {https://doi.org/10.1088/1361-6587/ae56ba} {\bibfield  {journal} {\bibinfo
  {journal} {Plasma Physics and Controlled Fusion}\ }\textbf {\bibinfo {volume}
  {68}},\ \bibinfo {pages} {045010} (\bibinfo {year}
  {2026}{\natexlab{b}})}\BibitemShut {NoStop}%
\end{thebibliography}%

\end{document}